\documentclass[12pt,english]{article}
\usepackage{mathptmx}
\usepackage{berasans}
\usepackage{beramono}

\usepackage[T1]{fontenc}
\usepackage[utf8]{inputenc}
\usepackage{geometry}
\usepackage{graphicx,float}
\usepackage{babel}
\usepackage{amsmath,amssymb,amsthm,mathrsfs,bm}
\usepackage{indentfirst}
\usepackage{enumitem}
\usepackage[authoryear,round]{natbib}
\usepackage{xcolor}
\usepackage[colorlinks=true, linkcolor=red, citecolor=blue, urlcolor=blue]{hyperref}
\usepackage{dsfont}
\usepackage{enumitem}
\usepackage{xcolor}
\allowdisplaybreaks[2]
\numberwithin{equation}{section}
\theoremstyle{plain}
\theoremstyle{plain}
\newtheorem{theorem}{Theorem}[section]
\newtheorem{proposition}{Proposition}[section]

\newtheorem{lemma}{Lemma}[section]

\theoremstyle{definition}
\newtheorem{definition}{Definition}[section]
\newtheorem{example}{Example}[section]
\newtheorem{remark}{Remark}[section]
\newtheorem{assumption}{Assumption}[section]
\DeclareMathOperator{\Id}{Id}
\DeclareMathOperator{\tr}{tr}
\DeclareMathOperator{\rank}{rank}
\DeclareMathOperator{\diag}{diag}
\DeclareMathOperator{\Cov}{Cov}

\newcommand{\R}{\mathbb R}
\newcommand{\E}{\mathbb E}
\newcommand{\PP}{\mathcal P}
\newcommand{\Leb}{\mathcal L}
\newcommand{\x}{\mathbf{x}}
\newcommand{\y}{\mathbf{y}}
\newcommand{\norm}[1]{\left\|#1\right\|}
\newcommand{\GW}{GW_2^2}
\newcommand{\EGW}{EGW_\varphi^2}
\newcommand{\J}{\mathcal J}
\providecommand{\doi}[1]{\href{https://doi.org/#1}{doi:\nolinkurl{#1}}}

\title{Monge Maps for the Gromov–Wasserstein Problem \\
with a Focus on Elliptical Marginals}
\author{\textit{Qiliang Huang$^{\rm a}$, \ Liulei Sun$^{\rm b}$, \ Jingping Yang$^{\rm a}$} \\
\small  {\textit{ $^{\rm a}$School of Mathematical Sciences, Peking University, China}} \\
\small {\textit{ $^{\rm b}$Department of Statistics and Actuarial Science, University of Waterloo, Canada}}
}
\date{}

\begin{document}
\maketitle

\begin{abstract}
In this paper, we study optimal couplings for the Gromov–Wasserstein problem. If both marginals in the problem have finite fourth moments and the source measure has a density, it is proved that every optimal coupling is induced by a (Monge) map when the dimension of the source measure exceeds that of the target measure. For elliptical marginals under some regularity conditions, we minimize the cost over jointly elliptical couplings with that generator and provide a family of optimizers. It is shown that each coupling in this family is optimal among all feasible couplings if and only if the dimensions of two marginal distributions coincide and the ordered dispersion eigenvalues are proportional. Due to the fact that explicit formulas for globally optimal maps are generally unavailable, this paper employs neural networks to approximate the optimal maps. The numerical results support our theoretical findings on the global optimality of jointly elliptical couplings.
\end{abstract}


\section{Introduction}
\label{sec:introduction}

Comparing probability measures on different metric spaces is widely studied in shape analysis \citep[see][]{memoli2007shape,solomon2016entropic}, computational biology \citep[see][]{demetci2022scot,cao2022pamona}, and natural language processing \citep[see][]{alvarezmelis2018gromov,grave2019wasserstein}. It is interesting to compare two measures when the underlying spaces have different dimensions. An approach is to use the Gromov--Wasserstein distance developed by \citet{memoli2011gromov}. Let \(\mu\) and \(\nu\) be probability measures on \(\R^m\) and \(\R^n\), respectively, and let \(\Pi(\mu,\nu)\) denote the set of couplings of \(\mu\) and \(\nu\). For \(p\geq 1\) and two  cost functions \(c_X:\R^m\times\R^m\to\R\) and \(c_Y:\R^n\times\R^n\to\R\), the Gromov--Wasserstein problem is given by
\[
\inf_{\pi\in\Pi(\mu,\nu)}
\iint \left|c_X(\x,\x')-c_Y(\y,\y')\right|^p
\,d\pi(\x,\y)d\pi(\x',\y').
\]

A special case arises when \(p=2\) and both cost functions are squared Euclidean distances. In this case, the squared \(L_2\)-Gromov--Wasserstein distance is given by
\begin{equation}\label{eq:gw}
GW_2^2(\mu,\nu) := \inf_{\pi\in\Pi(\mu,\nu)} \iint \Bigl( \|\mathbf{x} - \mathbf{x}'\|^2 - \|\mathbf{y} - \mathbf{y}'\|^2 \Bigr)^2\,d\pi(\mathbf{x},\mathbf{y})d\pi(\mathbf{x}',\mathbf{y}').
\end{equation}
In Problem~\eqref{eq:gw}, \(\mu\) and \(\nu\) are called the \emph{source measure} and the \emph{target measure}, respectively. A coupling \(\pi_*\in\Pi(\mu,\nu)\) is optimal if it attains the infimum in Problem~\eqref{eq:gw}. When both marginals have finite fourth moments, the infimum in Problem~\eqref{eq:gw} is attainable \citep{wang2025quadratic}, but since the objective is generally nonconvex in the coupling, the problem may have more than one minimizer \citep{delon2022gaussian}.

Dimension reduction aims to represent a high-dimensional distribution by a lower-dimensional one while retaining information. For this purpose, the Gromov--Wasserstein distance has been widely used in the literature. \citet{murray2025embeddings} studied dimension reduction by optimizing both a low-dimensional distribution and its coupling with the original distribution, and the conditions for every optimal coupling to be induced by a deterministic map are provided. \citet{vanassel2025distributional} studied a Gromov--Wasserstein problem in which both the locations and weights of low-dimensional representative points are optimized and developed a unified framework for jointly performing dimension reduction and clustering. Given several datasets with different numbers of points, \citet{peyrecuturi2016gromov} used the Gromov--Wasserstein framework to compute an average of their distance matrices. The  Gromov--Wasserstein distance has also been extended to compare directed networks with weighted edges \citep{chowdhurymemoli2019gromov}. \citet{vayer2019optimal} extended the Gromov--Wasserstein distance to account for both graph structure and node attributes when comparing two graphs.

The Wasserstein distance is a central concept in optimal transport. An important case is the \(L_2\)-Wasserstein distance, which is given by
\[
W_2^2(\mu,\nu):=\inf_{\pi\in\Pi(\mu,\nu)}
\int\norm{\x-\y}^2\,d\pi(\x,\y).
\]
Brenier's theorem \citep{brenier1991polar,santambrogio2015optimal} states that there is a unique optimal coupling induced by a deterministic map when both marginals have finite second moments and the source measure $\mu$ is absolutely continuous with respect to Lebesgue measure. Furthermore, this map is the gradient of a convex function. As a result, it is natural to ask whether a deterministic map can also induce an optimal coupling for the Gromov--Wasserstein problem. For Problem~\eqref{eq:gw}, \citet{dumont2025monge} proved that if \(m\ge n\), \(\mu\) and \(\nu\) have bounded supports, and \(\mu\) is absolutely continuous with respect to Lebesgue measure, then there exists an optimal coupling of the form
\begin{equation}
\label{eq:2-map}
\pi(d\x,d\y)=\mu(d\x)\Bigl[\lambda(\x)\,\delta_{T_1(\x)}(d\y)+\bigl(1-\lambda(\x)\bigr)\,\delta_{T_2(\x)}(d\y)\Bigr].
\end{equation}
Here the mappings \(T_1,T_2:\R^m\to\R^n\) and the function \(\lambda:\R^m\to[0,1]\) are Borel measurable, and \(\delta_{\mathbf{z}}\) denotes the point mass at \(\mathbf{z}\). This result shows that there exists an optimal coupling whose transition probability \(\pi(d\y\mid\x)\) is supported on at most two points depending on \(\x\). \citet{dumont2025monge} further established the existence of an optimal coupling induced by a deterministic map if the cross-covariance matrix of some optimal coupling satisfies an additional rank condition.

It is difficult to  find an explicit expression for such a map for general marginal distributions. For Gaussian marginals, \citet{delon2022gaussian} extended the analysis of the quadratic Wasserstein problem \citep{dowsonlandau1982,knott1984optimal,takatsu2011wasserstein} to the Gromov--Wasserstein problem. For Gaussian distributions \(\mu=N(\mathbf{m}_0,\Sigma_0)\) on \(\mathbb{R}^m\) and \(\nu=N(\mathbf{m}_1,\Sigma_1)\) on \(\mathbb{R}^n\), \citet{delon2022gaussian} restricted Problem~\eqref{eq:gw} to jointly Gaussian couplings and defined
\begin{equation*}
GGW_2^2(\mu,\nu) := \inf_{\pi\in\Pi_G(\mu,\nu)} \iint \Bigl(\|\mathbf{x}-\mathbf{x}'\|^2-\|\mathbf{y}-\mathbf{y}'\|^2\Bigr)^2\,d\pi(\mathbf{x},\mathbf{y})\,d\pi(\mathbf{x}',\mathbf{y}'),
\end{equation*}
where \(\Pi_G(\mu,\nu)\) denotes the set of jointly Gaussian distributions with marginals \(\mu\) and \(\nu\). When \(n\le m\) and \(\Sigma_0\) is positive definite, \citet{delon2022gaussian} obtained a family of optimal couplings for this restricted problem and showed that each optimal coupling in this family is induced by a deterministic affine map \(T_G:\mathbb{R}^m\to\mathbb{R}^n\) of the form
\begin{equation}
T_G(\mathbf{x})=\mathbf{m}_1+P_1 A P_0^\top(\mathbf{x}-\mathbf{m}_0),\label{TG}
\end{equation}
where the orthogonal matrices \(P_0\) and \(P_1\) are chosen so that
\begin{gather*}
\Sigma_0=P_0\operatorname{diag}(\alpha_1,\ldots,\alpha_m)P_0^\top,\ \alpha_1\ge\cdots\ge\alpha_m>0, \qquad
\Sigma_1=P_1\operatorname{diag}(\beta_1,\ldots,\beta_n)P_1^\top,\ \beta_1\ge\cdots\ge\beta_n\ge0.
\end{gather*}
The \(n\times m\) matrix \(A\) has diagonal entries \(A_{ii}=\varepsilon_i\sqrt{\beta_i/\alpha_i}\) for \(1\le i\le n\), and all other entries are zero, here each sign \(\varepsilon_i\in\{-1,1\}\) can be chosen independently. In fact, \(T_G\) in \eqref{TG} maps \(\mu\) to \(\nu\) by applying a linear transformation to the first \(n\) principal components of \(\mu\) in principal component analysis (PCA). \citet{delon2022gaussian} also conducted numerical experiments and conjectured that the coupling induced by \(T_G\) is also optimal for Problem~\eqref{eq:gw}.
This raises the question of whether the Gromov--Wasserstein problem can be solved explicitly for some special marginal distributions.


Elliptical distributions generalize the Gaussian family and are widely used in finance and insurance.
\citet{hu2010portfolio} and \citet{kan2017nonnormality} illustrated that multivariate Student \(t\) distributions fitted stock returns better than Gaussian distributions through empirical studies. \citet{ignatievalandsman2015tails} studied tail risk by symmetric generalised hyperbolic distributions. Both Student \(t\) and symmetric generalised hyperbolic distributions belong to the elliptical family. For portfolio selection, \citet{kan2025fattails} found that calibrating portfolio combination rules under heavy-tailed elliptical distributions improved the performance compared with Gaussian calibration. \citet{landsman2022downside} derived optimal portfolios for downside risk under elliptical return models. In light of these applications in finance and insurance, we consider extending the Gromov--Wasserstein analysis from Gaussian to elliptical marginals.

Our contributions are summarized as follows:
\begin{enumerate}[label=(\roman*),leftmargin=2.5em,itemsep=3pt,topsep=3pt,parsep=0pt]
\item For probability measures \(\mu\) on \(\mathbb{R}^m\) and \(\nu\) on \(\mathbb{R}^n\) with \(m>n\), we prove that every optimal coupling is induced by a deterministic map when \(\mu\) is absolutely continuous and both marginals have finite fourth moments. In this setting, the bounded support assumption of \citet{dumont2025monge}
is relaxed to a finite fourth moment condition, and no prior information
about an optimal coupling is required. Moreover, we address Conjecture~3.11 of
\citet{dumont2025monge} by providing a unique optimizer that is not induced by a map from the source measure to the target measure.
\item We extend the Gaussian-restricted result of \citet{delon2022gaussian} to elliptical marginals. We give explicit formulas for the optimal value and for a family of deterministic maps that induce an optimal coupling in the class of elliptical couplings. Moreover, we show that the restricted optimizer is globally optimal if and only if the dimensions of the two marginal distributions coincide and the ordered eigenvalues of the two dispersion matrices are proportional. In the Gaussian case, this disproves the conjecture of \citet{delon2022gaussian} in general. 
\item Using neural networks, we carry on numerical experiments to investigate the form of optimal Gromov--Wasserstein couplings between elliptical marginals. The numerical results support our theoretical findings on the global optimality of jointly elliptical couplings.
\end{enumerate}

The paper is organized as follows. Section~\ref{sec:monge} presents our theoretical results, beginning with notation and preliminaries in Section~\ref{subsec:notation}. For general marginals, Section~\ref{subsec:monge-results} gives sufficient conditions for every optimal coupling to be induced by a deterministic map. Section~\ref{subsec:elliptical-results} studies the Gromov--Wasserstein problem for elliptical marginals. Section~\ref{sec:numerical-experiments} conducts numerical experiments using neural networks to study the optimal maps for elliptical marginals. Section~\ref{sec:conclusion} concludes the paper.
All the proofs are presented in Appendix~\ref{sec:proofs}.

\section{Monge maps for general and elliptical marginals}
\label{sec:monge}
\subsection{Preliminaries}
\label{subsec:notation}

Throughout, \(\norm{\cdot}\) denotes the Euclidean norm of vectors. For \(p\ge1\),
we write \(\PP_p(\R^d)\) for the set of Borel probability measures on
\(\R^d\) with finite \(p\)-th moment. The point mass at
\(\mathbf{z}\in\R^d\) is denoted by \(\delta_{\mathbf{z}}\). For any $u\in \R$, write \(u_+=\max\{u,0\}\).

For a real matrix \(A=(A_{ij})\), the Frobenius and operator norms are defined as 
\[
\norm{A}_F=\left(\sum_{i,j}A_{ij}^2\right)^{1/2},\qquad
\norm{A}_{\mathrm{op}}=\sup_{\norm{\x}=1}\norm{A\x}.
\]
A real symmetric matrix \(A\) is positive definite (\(A\succ0\)) if
\(\mathbf{z}^\top A\mathbf{z}>0\) for every nonzero vector \(\mathbf{z}\),
and positive semidefinite (\(A\succeq0\)) if
\(\mathbf{z}^\top A\mathbf{z}\ge0\) for every \(\mathbf{z}\).

For probability measures \(\mu\) on \(\R^m\) and \(\nu\) on \(\R^n\),
the product measure \(\mu\otimes\nu\) is the joint law of the two independent
random vectors with marginals $\mu$ and $\nu$. 
A map provides another way to construct a coupling. If
\(\mathbf{X}\sim\mu\) and \(T:\R^m\to\R^n\) is Borel measurable, the pushforward measure denoted by \(T_\#\mu\) is the law of \(T(\mathbf{X})\), that is,
$(T_\#\mu)(B)=\mu(T^{-1}(B))$ for every Borel set $B\subseteq\R^n$.
When \(T_\#\mu=\nu\), we say that the
joint law of \((\mathbf{X},T(\mathbf{X}))\) is a coupling of \(\mu\)
and \(\nu\). Moreover, let \(\Id\) be the identity map on \(\R^m\).

\subsection{Monge maps of Gromov-Wasserstein problem}
\label{subsec:monge-results}
In this subsection, we provide the conditions for every minimizer of Problem~\eqref{eq:gw} to be induced by a deterministic map.

\begin{definition}
For probability measures \(\mu\) on \(\R^m\) and \(\nu\) on \(\R^n\), a coupling \(\pi\in\Pi(\mu,\nu)\) is of \emph{Monge} type if \(\pi=(\Id,T)_\#\mu\) for a Borel map \(T:\R^m\to\R^n\) satisfying \(T_\#\mu=\nu\). Equivalently, if \((\mathbf{X},\mathbf{Y})\sim\pi\), then there exists a deterministic map $T$ such that \(\mathbf{Y}=T(\mathbf{X})\) almost surely.
\end{definition}

The following theorem shows that under some conditions on the marginals, every optimal coupling is of Monge type, that is, every optimal coupling is induced by a deterministic map.

\begin{theorem}
\label{thm:monge}
Let \(m>n\ge1\), \(\mu\in\PP_4(\R^m)\) and \(\nu\in\PP_4(\R^n)\). Suppose that \(\mu\ll\Leb^m\). Then the infimum in Problem~\eqref{eq:gw} is attained, and every optimal coupling is induced by a deterministic map.
\end{theorem}

The following remark gives some comments on Theorem~\ref{thm:monge}.

\begin{remark}
\label{rmk:thm_2.1}
\begin{enumerate}[label=(\roman*),wide=0pt]
    \item In the dimension reduction case \(m>n\), Theorem~\ref{thm:monge} extends the result of \citet{dumont2025monge}. First, \citet{dumont2025monge} assumed compact support of both marginals, absolute continuity of the source measure \(\mu\), and the existence of an optimal coupling \(\pi_*\) satisfying a rank condition. Theorem~\ref{thm:monge} retains the absolute continuity assumption on \(\mu\) but relaxes the compact support assumption to a finite fourth moment condition on both marginals. Moreover, no prior information about any optimal coupling is required. Second, \citet{dumont2025monge} proved that at least one optimal coupling is of Monge type, and Theorem~\ref{thm:monge} shows that every optimal coupling is of Monge type.
    \item Restricting Problem~\eqref{eq:gw} to couplings of Monge type gives the following Gromov--Monge problem \citep{memoli2024comparison}, which is defined by
    \begin{equation}
    \label{eq:gm}
    \inf_{T_\#\mu=\nu} \iint\Bigl(\norm{\x-\x'}^2-\norm{T(\x)-T(\x')}^2\Bigr)^2\,d\mu(\x)d\mu(\x'),
    \end{equation}
    where the infimum is taken over all Borel maps \(T:\R^m\to\R^n\) satisfying \(T_\#\mu=\nu\). Under the assumptions of Theorem~\ref{thm:monge}, Problems~\eqref{eq:gw} and Problem~\eqref{eq:gm} are equivalent, that is, a map \(T_*\) minimizes Problem~\eqref{eq:gm} if and only if the coupling \(\pi_*=(\Id,T_*)_\#\mu\) minimizes Problem~\eqref{eq:gw}.
\end{enumerate}
\end{remark}

Theorem~\ref{thm:monge} shows that every optimal coupling is of Monge type when \(m>n\). This conclusion can fail when \(m=n\). In this case, \citet{dumont2025monge} proved that if both marginals have compact support and \(\mu\) is absolutely continuous, then there exists an optimal coupling of the form given in Equation~\eqref{eq:2-map}. A natural question is whether these assumptions guarantee the existence of at least one optimal coupling of Monge type. The following example gives a negative answer to this question. 

\begin{example}
\label{ex:equal-dimension-nonmonge}
Suppose that
\begin{gather*}
\mu=\frac9{10}\operatorname{Unif}[0,1]+\frac1{10}\operatorname{Unif}[40,41], \qquad
\nu=\frac12g_\#\mu+\frac12(-g)_\#\mu,
\end{gather*}
where $g(x)=\sqrt{h((x-4.5)^2)}$ and $h(t)=t+19\bigl[(t-12)_+-(t-21)_+\bigr]$. Then the unique minimizer of Problem~\eqref{eq:gw} is not of Monge type,
\[
\pi_*(dx,dy)
=\mu(dx)\left[\frac12\delta_{g(x)}(dy)+\frac12\delta_{-g(x)}(dy)\right].
\]
\end{example}

\subsection{Gromov--Wasserstein optimization with elliptical marginals}
\label{sec:elliptical}
\label{subsec:elliptical-results}
\label{subsec:global-results}

Theorem~\ref{thm:monge} establishes the existence of Monge maps for general marginals.
This section focuses on elliptical marginals. We derive explicit solutions within the elliptical coupling class and determine when these solutions are globally optimal.

\begin{definition}[\cite{mcneil2005qrm}]
\label{def:elliptical}
Let \(d\ge1\).
\begin{enumerate}[label=\arabic*.,leftmargin=2.5em]
\item A continuous function \(\varphi:[0,\infty)\to\R\) with \(\varphi(0)=1\) is called an admissible characteristic generator in dimension \(d\) if \(\mathbf{t}\mapsto\varphi(\norm{\mathbf{t}}^2)\) is a characteristic function on \(\R^d\). We denote the class of such functions by \(\Psi_d\).
\item A random vector \(\mathbf{Z}\in\R^d\) follows an elliptical distribution if there exist \(\mathbf{a}\in\R^d\), a symmetric matrix \(\Omega\succeq0\), and a continuous function \(\varphi:[0,\infty)\to\R\) with \(\varphi(0)=1\) such that $\E e^{i\mathbf{t}^\top \mathbf{Z}}
=e^{i\mathbf{t}^\top\mathbf{a}}\varphi(\mathbf{t}^\top\Omega\mathbf{t})$ for every \(\mathbf{t}\in\R^d\).
We write \(\mathbf{Z}\sim E_d(\mathbf{a},\Omega,\varphi)\), where \(\mathbf{a}\) is the \emph{location parameter}, \(\Omega\) is the \emph{dispersion matrix}, and \(\varphi\) is the \emph{characteristic generator}.
\end{enumerate}
\end{definition}

In the following, some examples of elliptical distributions and their corresponding characteristic generators are provided.

\begin{example}\label{ex:elliptical-generators}
\begin{enumerate}[label=(\roman*),wide=0pt]
\item {\bf Gaussian distribution.} Let the generator be given by
\[
\varphi(u)=e^{-u/2},\qquad u\geq 0,
\]
then the elliptical distribution \(E_d(\mathbf{a},\Omega,\varphi)\) is the multivariate Gaussian distribution \(N(\mathbf{a},\Omega)\).

\item {\bf Student \(t\) distribution.} For \(k>0\), let the generator be given by
\[
\varphi_k(u)
=\frac{(\sqrt{ku})^{k/2}K_{k/2}(\sqrt{ku})}
{2^{k/2-1}\Gamma(k/2)},
\qquad u>0,
\]
with \(\varphi_k(0)=1\). Here \(K_\alpha\) is the modified Bessel function of the second kind, defined by
\[
K_\alpha(z)=\int_0^\infty e^{-z\cosh t}\cosh(\alpha t)\,dt,
\qquad \alpha\in\R,\quad z>0.
\]
Then the elliptical distribution \(E_d(\mathbf{a},\Omega,\varphi_k)\) is the multivariate Student \(t\) distribution with \(k\) degrees of freedom, location \(\mathbf{a}\), and dispersion matrix \(\Omega\). This distribution has a finite fourth moment when \(k>4\).

\item {\bf Symmetric generalized hyperbolic distribution \citep{ignatievalandsman2015tails}.} For \(\lambda\in\R\) and \(\chi,\omega>0\), let the generator be given by
\[
\varphi_{\lambda,\chi,\omega}(u)
=\left(\frac{\omega}{\omega+u}\right)^{\lambda/2}
\frac{K_\lambda\!\left(\sqrt{\chi(\omega+u)}\right)}
     {K_\lambda(\sqrt{\chi\omega})},
\qquad u\ge0,
\]
then the elliptical distribution \(E_d(\mathbf{a},\Omega,\varphi_{\lambda,\chi,\omega})\) is the symmetric generalized hyperbolic distribution with location \(\mathbf{a}\), dispersion matrix \(\Omega\), and parameters \((\lambda,\chi,\omega)\).
\end{enumerate}
\end{example}

Throughout this subsection, we impose the following assumptions on the marginal distributions and their common characteristic generator \(\varphi\).

\begin{assumption}
\label{generator assumption}
For \(m\ge n\ge1\), the following assumptions hold: 
\begin{enumerate}[label=(E\arabic*),leftmargin=3em]
\item \(\varphi\in\Psi_{m+n}\) is nonconstant.
\item The distribution \(E_{m+n}(\mathbf{0},I_{m+n},\varphi)\) has finite fourth moment, and \(\varphi\) is twice continuously differentiable on a right neighborhood of zero. 
\item \(\Sigma_0\in\R^{m\times m}\), \(\Sigma_1\in\R^{n\times n}\)       are positive definite, and       \(\mu=E_m(\mathbf{m}_0,\Sigma_0,\varphi)\),       \(\nu=E_n(\mathbf{m}_1,\Sigma_1,\varphi)\).
\end{enumerate}
\end{assumption}

We first consider the special case in which the coupling of \(\mu\) and \(\nu\) is jointly elliptical with the fixed characteristic generator \(\varphi\). For \(C\in\R^{m\times n}\), denote
\begin{equation}
\label{eq:elliptical-class}
\begin{split}
\Omega_C&=
\begin{pmatrix}\Sigma_0&C\\C^\top&\Sigma_1\end{pmatrix},
\qquad
\mathcal C(\Sigma_0,\Sigma_1)=\{C:\Omega_C\succeq0\},\\
\pi_C&=E_{m+n}((\mathbf{m}_0,\mathbf{m}_1),\Omega_C,\varphi),
\qquad
\Pi_\varphi^{\mathrm{ell}}(\mu,\nu)
=\{\pi_C:C\in\mathcal C(\Sigma_0,\Sigma_1)\}.
\end{split}
\end{equation}
Define 
\begin{equation}
\label{eq:egw}
\EGW(\mu,\nu)
:=
\inf_{\pi\in\Pi_\varphi^{\mathrm{ell}}(\mu,\nu)}
\iint \bigl(\norm{\x-\x'}^2-\norm{\y-\y'}^2\bigr)^2\,d\pi(\x,\y)\,d\pi(\x',\y').
\end{equation}
Problem~\eqref{eq:egw} restricts Problem~\eqref{eq:gw} to jointly elliptical couplings with the fixed generator \(\varphi\). For Gaussian marginals, \citet{delon2022gaussian} gave an explicit solution to the corresponding problem over jointly Gaussian couplings. To extend their result to joint elliptical marginals, we first express the Gromov-Wasserstein cost of each admissible coupling in terms of \(\varphi\) and the blocks \(\Sigma_0,\Sigma_1,C\) of its joint dispersion matrix. For simplicity, denote 
$$\J(\pi) = \iint \bigl(\norm{\x-\x'}^2-\norm{\y-\y'}^2\bigr)^2\,d\pi(\x,\y)\,d\pi(\x',\y').$$

\begin{proposition}
\label{prop:elliptical-objective}
Under \textup{Assumption~\ref{generator assumption}}, we have
\begin{equation}
\label{eq:elliptical-value}
\J(\pi_C)=4(\varphi^2)''(0) \times
\left[
(\tr\Sigma_0-\tr\Sigma_1)^2
+2\tr(\Sigma_0^2)+2\tr(\Sigma_1^2)-4\norm C_F^2
\right]
\end{equation}
for every \(C\in\mathcal C(\Sigma_0,\Sigma_1)\) with $(\varphi^2)''(0) > 0$.
\end{proposition}

In Problem~\eqref{eq:egw}, the common generator \(\varphi\) and the marginal dispersion matrices \(\Sigma_0,\Sigma_1\) are fixed. Therefore, Proposition~\ref{prop:elliptical-objective} reduces the problem to maximizing \(\norm{C}_F^2\) over \(\mathcal C(\Sigma_0,\Sigma_1)\). The following theorem gives the optimal value and a family of optimal couplings induced by affine maps.

\begin{theorem}
\label{thm:elliptical}
Under \textup{Assumption~\ref{generator assumption}}, write the ordered spectral decompositions as
\begin{equation}
\label{eq:marginal-spectra}
\left\{
\begin{aligned}
\Sigma_0&=P_0\diag(\alpha_1,\ldots,\alpha_m)P_0^\top,
&\alpha_1&\ge\cdots\ge\alpha_m>0,\\
\Sigma_1&=P_1\diag(\beta_1,\ldots,\beta_n)P_1^\top,
&\beta_1&\ge\cdots\ge\beta_n>0,
\end{aligned}
\right.
\end{equation}
where \(P_0,P_1\) are orthogonal.
Then the infimum in Problem~\eqref{eq:egw} is attained and
\begin{equation}
\label{eq:elliptical-minimum}
\EGW(\mu,\nu)=4(\varphi^2)''(0)
\left[
\left(\sum_{i=1}^m\alpha_i-\sum_{j=1}^n\beta_j\right)^2
+2\sum_{i=1}^m\alpha_i^2+2\sum_{j=1}^n\beta_j^2
-4\sum_{i=1}^n\alpha_i\beta_i
\right].
\end{equation}
For signs \(\varepsilon_i\in\{-1,1\}\), define
\begin{gather}
A_{\mathrm{ell}}
=P_1
\begin{pmatrix}
\diag(\varepsilon_i\sqrt{\beta_i/\alpha_i})_{i=1}^n
&0_{n\times(m-n)}
\end{pmatrix}P_0^\top,
\label{eq:elliptical-linear-part}\\
T_{\mathrm{ell}}(\x)
=\mathbf{m}_1+
A_{\mathrm{ell}}(\x-\mathbf{m}_0).
\label{eq:elliptical-map}
\end{gather}
Then $\pi_{C_*}=(\Id,T_{\mathrm{ell}})_\#\mu$ with $C_*=\Sigma_0A_{\mathrm{ell}}^\top$ is an optimal coupling for Problem~\eqref{eq:egw}.
\end{theorem}


\begin{remark}
(i). For the Gaussian generator \(\varphi(u)=e^{-u/2}\), we have \((\varphi^2)''(0)=1\). The optimal value in Equation~\eqref{eq:elliptical-minimum} and the map in Equation~\eqref{eq:elliptical-map} reduce to the Gaussian-restricted solution obtained by \citet{delon2022gaussian}.

(ii). Every optimal coupling in \(\Pi_\varphi^{\mathrm{ell}}(\mu,\nu)\) has singular joint dispersion, even though the marginal dispersion matrices are positive definite. If the admissible class is restricted to \(\Omega_C\succ0\), the value in Equation~\eqref{eq:elliptical-minimum} remains the infimum but is not attained. 
\end{remark}

Theorem~\ref{thm:elliptical} gives the optimal value and an explicit minimizer within the jointly elliptical family. Since the elliptical class is contained in \(\Pi(\mu,\nu)\), one always has \(\GW(\mu,\nu)\le\EGW(\mu,\nu)\). We now examine when the coupling induced by the map in Equation~\eqref{eq:elliptical-map} is optimal among all couplings in \(\Pi(\mu,\nu)\). In the Gaussian case, \citet{delon2022gaussian} conjectured that the optimizer of the Gaussian-restricted problem also solves the unrestricted Gromov--Wasserstein problem. The following theorem provides necessary and sufficient conditions for global optimality in the more general setting of elliptical marginals.

\begin{theorem}
\label{thm:global}
Under \textup{Assumption~\ref{generator assumption}}, let \(\alpha_1\ge\cdots\ge\alpha_m>0\) and \(\beta_1\ge\cdots\ge\beta_n>0\) be the eigenvalues of \(\Sigma_0\) and \(\Sigma_1\), respectively. Then the coupling induced by affine map \(T_{\mathrm{ell}}\) in Equation~\eqref{eq:elliptical-map} is a minimizer of Problem~\eqref{eq:gw} if and only if
$m=n$ and there exists some constant \(c>0\) such that $\beta_i=c\alpha_i$ for every $1\le i\le m$.
\end{theorem}


\begin{remark}
(i). For Gaussian marginals, Theorem~\ref{thm:global} shows that the Gaussian-restricted optimizer is globally optimal if and only if the dimensions of two marginal distributions coincide and the ordered covariance eigenvalues are proportional.
\citet{delon2022gaussian} proved the sufficiency of this condition, and the necessity established here disproves their conjecture in general.

(ii). Every affine map \(T(\x)=A\x+\mathbf{b}\) satisfying \(T_\#\mu=\nu\) induces a coupling \((\Id,T)_\#\mu\) in \(\Pi_\varphi^{\mathrm{ell}}(\mu,\nu)\). Since an affine map attains the minimum over this class, \(\EGW(\mu,\nu)\) is also the minimum cost over all such affine maps. Under Assumption~\ref{generator assumption}, if \(m>n\) and \(\mu\ll\Leb^m\), Theorems~\ref{thm:monge} and~\ref{thm:global} imply that every minimizer of Problem~\eqref{eq:gw} is not induced by an affine map.
\end{remark}

\section{Numerical approximation of Monge maps using neural networks}
\label{sec:numerical-experiments}

In Section~\ref{sec:monge}, Theorem~\ref{thm:monge} shows that every optimal coupling in the dimension-reduction case is induced by a deterministic map. For elliptical marginals, Theorem~\ref{thm:global} characterizes when such a coupling can be induced by an affine map. When these conditions fail, neural networks can be applied to approximate maps that induce optimal couplings, and the properties of the maps can be illustrated numerically.
In this section, we conduct  numerical experiments between a source measure \(\mu\) on \(\R^2\) and a target measure \(\nu\) on \(\R\) that cover Gaussian, Student \(t\), and symmetric generalized hyperbolic marginals. Assume that both marginals have finite fourth moments.

According to Remark~\ref{rmk:thm_2.1}(ii), finding an optimal coupling for Problem~\eqref{eq:gw} is equivalent to finding a Borel map \(T:\R^2\to\R\) satisfying \(T_\#\mu=\nu\) that minimizes
\begin{equation}
    \label{eq:map cost}
    \iint\Bigl(\norm{\x-\x'}^2-\bigl(T(\x)-T(\x')\bigr)^2\Bigr)^2\,d\mu(\x)d\mu(\x').
\end{equation}
Throughout this section, we refer to the value above as the cost of the map \(T\).

\subsection{Numerical methodology}
\label{subsec:neural-map}

Since the target measure \(\nu\) is one-dimensional, a transport map from \(\mu\) to \(\nu\) can be constructed by ordering points in the source measure \(\mu\) and then assigning them the corresponding quantiles of \(\nu\). To learn this ordering, we use a neural network to fit a score function \(s_{\bm{\theta}}:\R^2\to\R\). For each \(\x\in\R^2\), the score \(s_{\bm{\theta}}(\x)\) determines the relative position of its image in the target distribution.

\paragraph{From a score function to a map.} Let \(\mathbf{X}\sim\mu\). For a fixed score function \(s_{\bm{\theta}}\) fitted from a neural network, suppose that \(s_{\bm{\theta}}(\mathbf{X})\) has a continuous distribution function \(F_{\bm{\theta}}\). The map
\begin{equation}
    \label{map and score}
    T_{\bm{\theta}}(\x)=Q_\nu\!\left(F_{\bm{\theta}}(s_{\bm{\theta}}(\x))\right)
\end{equation}
preserves the ordering determined by \(s_{\bm{\theta}}\) and satisfies \(T_{\bm{\theta}}(\mathbf{X})\sim\nu\), where \(Q_\nu\) is the quantile function of \(\nu\). In other words, the percentile of the score \(s_{\bm{\theta}}(\x)\) determines the mapped value \(T_{\bm{\theta}}(\x)\).

\paragraph{Learning the score function.} According to the cost function~\eqref{eq:map cost} and Equation~\eqref{map and score}, our goal is to learn a score function \(s_{\bm{\theta}}\) that minimizes the following loss function
\[
\mathcal L(\bm{\theta})
=\E\!\left[
\left(
\norm{\mathbf X-\mathbf X'}^2
-\left(
Q_\nu(F_{\bm{\theta}}(s_{\bm{\theta}}(\mathbf X)))
-
Q_\nu(F_{\bm{\theta}}(s_{\bm{\theta}}(\mathbf X')))
\right)^2
\right)^2
\right],
\]
where \(\mathbf X'\) is an independent copy of \(\mathbf X\).
Since the distribution function \(F_{\bm{\theta}}\) is unavailable in closed form in general, we propose a method for approximating the loss function \(\mathcal L(\bm{\theta})\) as follows.

Let \(\x_1,\ldots,\x_B\) be independent samples from \(\mu\) and compute their scores \(s_i(\bm{\theta})=s_{\bm{\theta}}(\x_i)\). To normalize the scores without changing their relative order, let
\[
\tilde s_i(\bm{\theta})
=\frac{s_i(\bm{\theta})-\bar s(\bm{\theta})}
{\sigma_s(\bm{\theta})},
\qquad
z_i(\bm{\theta})
=\frac{2}{\pi}\arctan\!\bigl(\tilde s_i(\bm{\theta})\bigr),
\]
where \(\bar s(\bm{\theta})\) and \(\sigma_s(\bm{\theta})\) denote the mean and standard deviation of the scores. For \(i=1,\ldots,B\), define
\[
u_i(\bm{\theta})
=\frac1B\sum_{j=1}^{B}
L_h\!\bigl(z_i(\bm{\theta})-z_j(\bm{\theta})\bigr),
\]
where \(L_h\) is the distribution function of a centered Laplace random variable with scale \(h>0\). Then \(u_i(\bm{\theta})\) approximate the percentile of the \(i\)-th point and the corresponding mapped value, that is,
\[
u_i(\bm{\theta})
\approx F_{\bm{\theta}}(s_{\bm{\theta}}(\x_i)).
\]
These approximations yield the empirical loss
\[
\widehat{\mathcal L}_B(\bm{\theta})
=\frac{1}{B^2}\sum_{i,j=1}^{B}
\left(\norm{\x_i-\x_j}^2
-\bigl(Q_\nu(u_i(\bm{\theta}))
-Q_\nu(u_j(\bm{\theta}))\bigr)^2\right)^2,
\]
and we know that $\widehat{\mathcal L}_B(\bm{\theta}) \approx \mathcal L(\bm{\theta}).$
The neural network is trained to learn the score function \(s_{\bm{\theta}}\) by minimizing the empirical loss \(\widehat{\mathcal L}_B(\bm{\theta})\). Then the corresponding map \(T_{\bm{\theta}}\) is obtained from \(s_{\bm{\theta}}\) using Equation~\eqref{map and score}.

\subsection{Numerical results of elliptical marginals}

\subsubsection{Gaussian marginals}
\label{subsec:gaussian-experiments}
For Gaussian marginals, we investigate numerically  how the form of optimal maps changes with parameters of the source distribution. The experiments also illustrate the relationship between the optimal map and the optimal affine map. Here the optimal map is approximated using the numerical method proposed in Section~\ref{subsec:neural-map}, and the optimal affine map \(T_{\mathrm{ell}}\) is given in Theorem~\ref{thm:elliptical}.

Suppose that \(\mu=N(\mathbf{0},\Sigma_0)\) and \(\nu=N(0,1)\). The quantile function of the target measure is then \(Q_\nu=\Phi^{-1}\), where \(\Phi\) is the standard normal distribution function. The covariance matrix $\Sigma_0$ is written as
\[
\Sigma_0=
\begin{pmatrix}
\sigma & \rho\sqrt{\sigma}\\
\rho\sqrt{\sigma} & 1
\end{pmatrix},
\]
where \(\sigma\) is the variance of \(X_1\) and \(\rho\) is the correlation between \(X_1\) and \(X_2\). The effects of \(\sigma\) and \(\rho\) on the optimal coupling are investigated below.

\begin{figure}[t]
\centering
\includegraphics[width=0.65\linewidth]{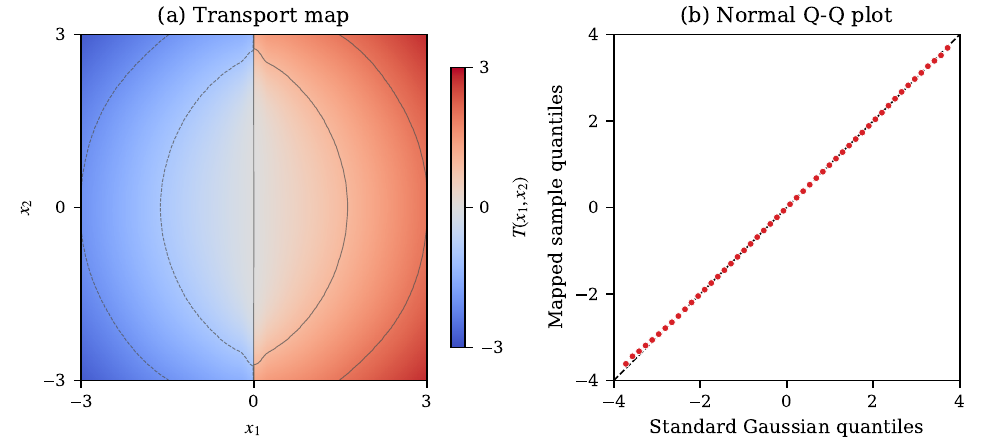}
\caption{Transport map and normal Q--Q plot for \(\sigma=2\) and \(\rho=0\).}
\label{fig:gw-baseline}
\end{figure}

For \((\sigma,\rho)=(2,0)\), Figure~\ref{fig:gw-baseline} shows the optimal map \(T\) in panel~(a) and a normal Q--Q plot in panel~(b). The points in the Q--Q plot lie close to the diagonal, consistent with the marginal constraint \(T_\#\mu=\nu\).

\begin{figure}[t]
\centering
\includegraphics[width=0.75\linewidth]{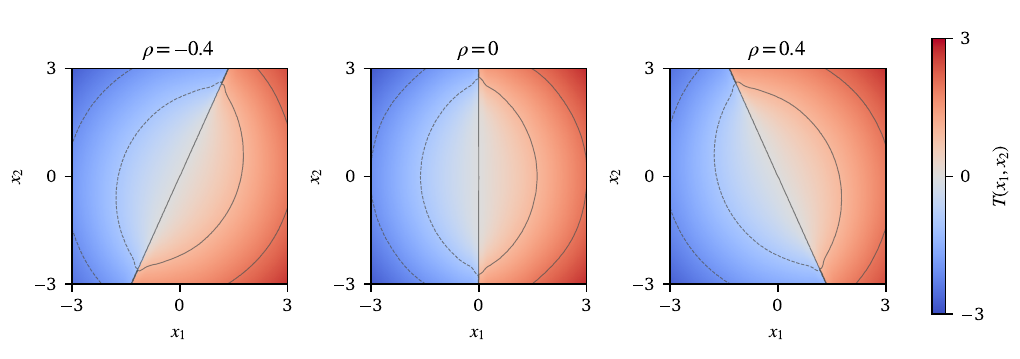}
\caption{Optimal maps for \(\sigma=2\) and three values of \(\rho\).}
\label{fig:gw-correlation}
\end{figure}

Figure~\ref{fig:gw-correlation} shows the optimal maps for \(\sigma=2\) and \(\rho=-0.4,0,0.4\). As \(\rho\) varies, the orientation of the level curves follows the rotation of the source measure's principal axes. The heatmaps for \(\rho=-0.4\) and \(\rho=0.4\) are mirror images across the \(x_1\)-axis, and the two cases have the same Gromov-Wasserstein cost.

\begin{figure}[t]
\centering
\includegraphics[width=0.75\linewidth]{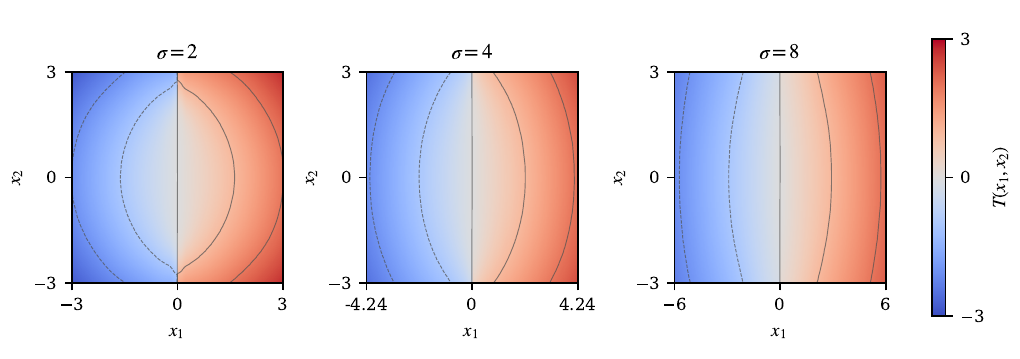}
\caption{Optimal maps for \(\rho=0\) and three values of \(\sigma\).}
\label{fig:gw-variance}
\end{figure}

Figure~\ref{fig:gw-variance} shows the optimal maps for \(\rho=0\) and \(\sigma=2,4,8\). As the variance \(\sigma\) increases, the level curves of maps become closer to vertical lines, indicating that the map depends increasingly on the first coordinate \(x_1\). The optimal affine map \(T_{\mathrm{ell}}(\x)=x_1/\sqrt{\sigma}\) uses only this coordinate. Table~\ref{tab:gw-gaussian-costs} shows that the gap between its Gromov-Wasserstein cost and that of the optimal map decreases as the variance of $x_1$ increases, which also indicates that the optimal map gets closer to the affine map as $\sigma$ increases.

\begin{table}[t]
\centering
\caption{Costs for Gaussian marginals.}
\label{tab:gw-gaussian-costs}
\begin{tabular}{cccccc}
\hline
\(\sigma\) & \(\rho\) & Optimal affine cost & Optimal cost & Difference & Reduction (\%)\\
\hline
2 & \(0\)      &  32.00 &  31.1075 & 0.8925 & 2.789\\
4 & \(0\)      & 144.00 & 143.6061 & 0.3939 & 0.274\\
8 & \(0\)      & 656.00 & 655.8213 & 0.1787 & 0.027\\
\hline
\end{tabular}
\end{table}

In summary, the numerical results for Gaussian marginals suggest that the level curves of the optimal map rotate with the principal axes of the source distribution as the correlation coefficient changes. As the gap between the two eigenvalues of \(\Sigma_0\) increases, the optimal map becomes closer to the optimal affine map, and the difference between their costs decreases.

\subsubsection{The Student \(t\) and symmetric generalized hyperbolic distributions}
\label{subsec:other-elliptical-experiments}

Next, we consider two elliptical marginals, the Student \(t\) and symmetric generalized hyperbolic distributions (see Example~\ref{ex:elliptical-generators}). As in the Gaussian case, the dispersion matrices are fixed at \(\Sigma_0=\diag(2,1)\) and \(\Sigma_1=(1)\). By Theorem~\ref{thm:elliptical}, \(T_{\mathrm{ell}}(\x)=x_1/\sqrt{2}\) minimizes the cost among all affine maps. Within each family, the experiments examine how the parameters of marginal distributions affect the shape of the optimal map and the reduction in Gromov--Wasserstein cost relative to \(T_{\mathrm{ell}}\).

\paragraph{Student \(t\) marginals.} Suppose both marginals have \(k\) degrees of freedom, with \(k>4\) so that their fourth moments are finite. Their covariances are \(\frac{k}{k-2} \Sigma_0\) and \(\frac{k}{k-2} \Sigma_1\), respectively. The affine cost is
\[
\J((\Id,T_{\mathrm{ell}})_\#\mu)=\frac{32k^2(k-3)}{(k-2)^2(k-4)}.
\]
As \(k\) tends to infinity, the marginals converge to the Gaussian pair with \((\sigma,\rho)=(2,0)\) in Section~\ref{subsec:gaussian-experiments}.

\begin{figure}[H]
\centering
\includegraphics[width=0.75\linewidth]{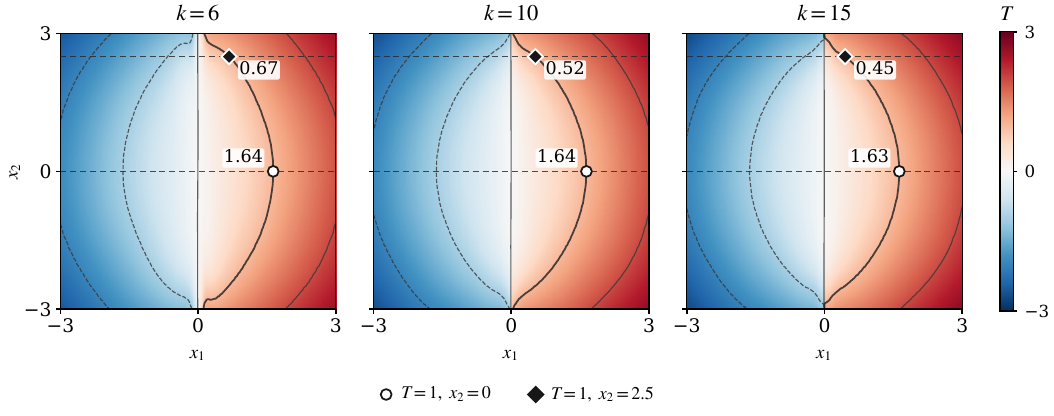}
\caption{Optimal maps for Student \(t\) marginals.}
\label{fig:gw-student-maps}
\end{figure}

At \(x_2=0\), all three optimal maps in Figure~\ref{fig:gw-student-maps} reach the value curve \(T(\x) = 1\) near \(x_1=1.64\). At \(x_2=2.5\), the level curve \(T(\x) = 1\) is reached at smaller $x_1$ as the degrees of freedom increase. According to Table~\ref{tab:gw-student-costs}, the gap between the Gromov-Wasserstein costs of the optimal map and the best affine map also goes down as the degrees of freedom increase.

\begin{table}[H]
\centering
\caption{Costs for Student \(t\) marginals.}
\label{tab:gw-student-costs}
\begin{tabular}{ccccc}
\hline
\(k\) & Optimal affine cost & Optimal cost & Difference & Reduction (\%)\\
\hline
\(6\) & 108.0000 & 101.3217 & 6.6783 & 6.18\\
\(10\) & 58.3333 & 55.8332 & 2.5001 & 4.29\\
\(15\) & 46.4766 & 44.7760 & 1.7006 & 3.66\\
\(\infty\) (Gaussian) & 32.0000 & 31.1075 & 0.8925 & 2.79\\
\hline
\end{tabular}
\end{table}

\paragraph{Symmetric generalized hyperbolic marginals.} Let \(\mathbf{X}\) and \(Y\) have centered symmetric generalized hyperbolic distributions on \(\R^2\) and \(\R\), respectively, with common parameters \((\lambda,\chi,\omega)\). We fix the dispersion matrix of \(\mathbf{X}\) at \(\Sigma_0=\diag(2,1)\) and the dispersion of \(Y\) at \(1\). As in Example~\ref{ex:elliptical-generators} (ii), let \(K_\alpha\) denote the modified Bessel function of the second kind of order \(\alpha\). The covariance of $\mu$ and the variance of $\nu$ are
\[
\Cov(\mathbf{X})
=\sqrt{\frac{\chi}{\omega}}\,
  \frac{K_{\lambda+1}(\sqrt{\chi\omega})}{K_\lambda(\sqrt{\chi\omega})}\,\Sigma_0
  \quad\text{and}\quad
\operatorname{Var}(Y)
=\sqrt{\frac{\chi}{\omega}}\,
  \frac{K_{\lambda+1}(\sqrt{\chi\omega})}
 {K_\lambda(\sqrt{\chi\omega})}.
\]
By Theorem~\ref{thm:elliptical}, the map \(T_{\mathrm{ell}}(\x)=x_1/\sqrt{2}\) attains the minimum Gromov-Wasserstein cost over all feasible affine maps with the value
\[
\J\bigl((\Id,T_{\mathrm{ell}})_\#\mu\bigr)
=16\frac{\chi}{\omega}
\left[
  \frac{K_{\lambda+2}(\sqrt{\chi\omega})}
       {K_\lambda(\sqrt{\chi\omega})}
  +\left(
    \frac{K_{\lambda+1}(\sqrt{\chi\omega})}
         {K_\lambda(\sqrt{\chi\omega})}
  \right)^2
\right].
\]
Starting from the reference case \((\lambda,\chi,\omega)=(-1/2,1,1)\), we vary one parameter at a time. 

\begin{figure}[t]
\centering
\includegraphics[width=0.75\linewidth]{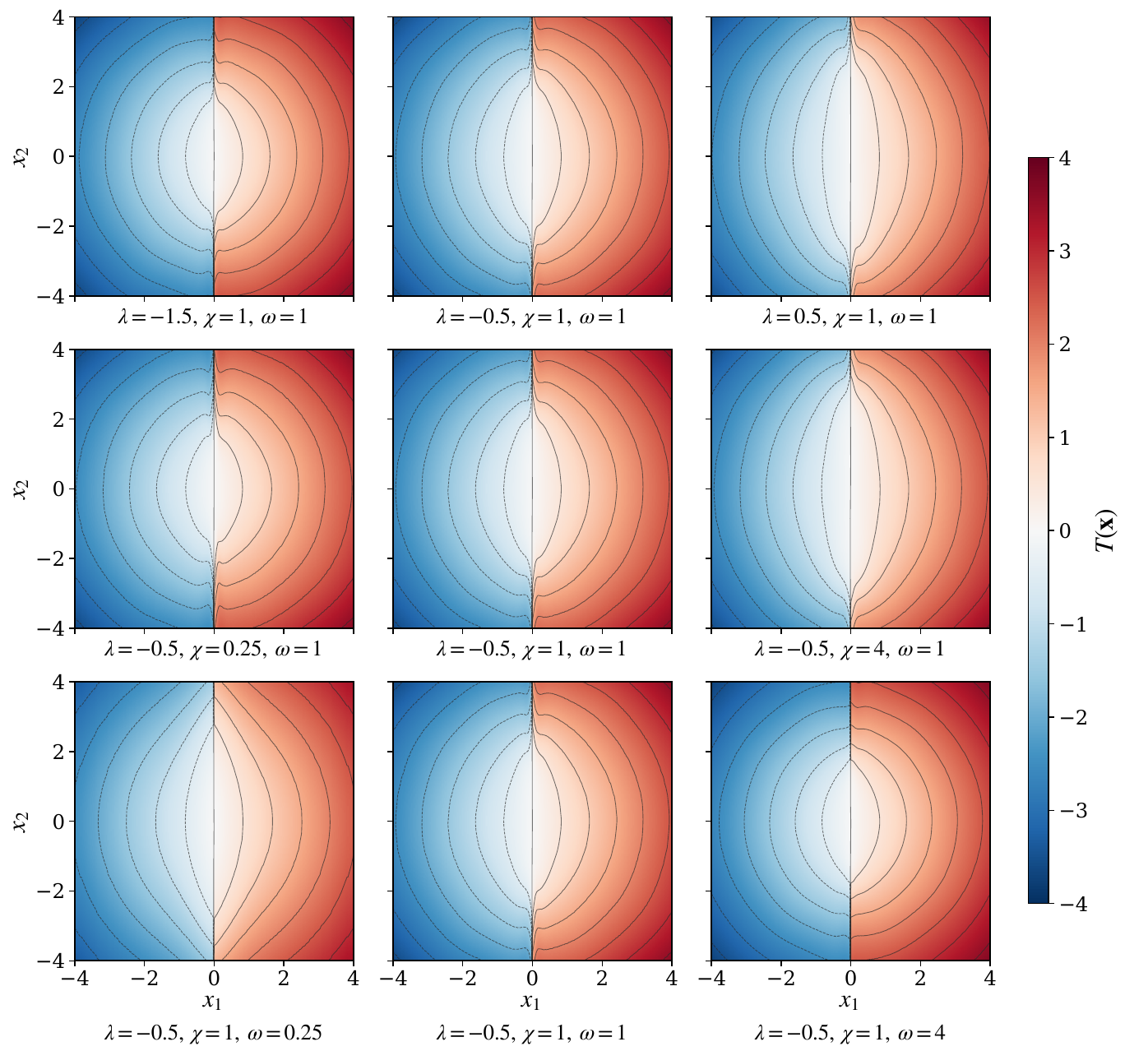}
\caption{Optimal maps for symmetric generalized hyperbolic marginals.}
\label{fig:gw-sgh-maps}
\end{figure}

Figure~\ref{fig:gw-sgh-maps} shows the optimal maps.
With \(\chi=\omega=1\), the level curves in the first row of Figure~\ref{fig:gw-sgh-maps} become flatter as \(\lambda\) increases. The optimal map gets closer to the optimal affine map \(T_{\mathrm{ell}}(\x)=x_1/\sqrt{2}\), whose value depends only on the first coordinate. For \(\chi=\omega=1\), Table~\ref{tab:gw-sgh-costs} shows that as \(\lambda\) increases from \(-1.5\) to \(0.5\), the estimated gap increases from \(0.7421\) to \(9.5323\), while the estimated percentage reduction decreases from \(6.18\%\) to \(5.42\%\).

If \(\mathbf{Z}\) has a centered symmetric generalized hyperbolic distribution with parameters \((\lambda,\chi,\omega)\), then \(a\mathbf{Z}\) has a centered symmetric generalized hyperbolic distribution with parameters \((\lambda,a^2\chi,\omega/a^2)\) with the same dispersion matrix for any $a>0$. Thus, for fixed \(\lambda, \chi, \omega\), we have
\[
\GW\!\left(\mu_{\lambda,a^2\chi,\omega/a^2},
           \nu_{\lambda,a^2\chi,\omega/a^2}\right)
=a^4\,\GW\!\left(\mu_{\lambda,\chi,\omega},
                  \nu_{\lambda,\chi,\omega}\right).
\]
Take \(a=2\), \(\chi=0.25\), and \(\omega=1\), with \(\lambda=-1/2\) fixed. When \(\mathbf{Z}\) has parameters \((-1/2,0.25,1)\), \(2\mathbf{Z}\) has parameters \((-1/2,1,0.25)\). Thus, passing from \((\chi,\omega)=(0.25,1)\) to \((1,0.25)\) multiplies both the unrestricted minimum cost and the minimum cost over all affine maps by \(16\). Their absolute difference also increases by a factor of \(16\). The percentage difference remains unchanged under this scaling. As we can see from Table~\ref{tab:gw-sgh-costs}, the same relation holds for the pair \((\chi,\omega)=(1,4)\) and \((4,1)\) as well.

\begin{table}[t]
\centering
\caption{Costs for symmetric generalized hyperbolic marginals.}
\label{tab:gw-sgh-costs}
\begin{tabular}{lcccrrrr}
\hline
Parameter varied & \(\lambda\) & \(\chi\) & \(\omega\) & Affine cost & Optimal cost & Gap & Reduction (\%)\\
\hline
\(\lambda\) & \(-1.5\) & \(1\) & \(1\) &  12.0000 &  11.2579 & 0.7421 & 6.18\\
            & \(-0.5\) & \(1\) & \(1\) &  48.0000 &  45.0796 & 2.9204 & 6.08\\
            & \( 0.5\) & \(1\) & \(1\) & 176.0000 & 166.4677 & 9.5323 & 5.42\\
\hline
\(\chi\)    & \(-0.5\) & \(0.25\) & \(1\) &  16.0000 &  14.7673 & 1.2327 & 7.70\\
            & \(-0.5\) & \(1\)    & \(1\) &  48.0000 &  45.0796 & 2.9204 & 6.08\\
            & \(-0.5\) & \(4\)    & \(1\) & 160.0000 & 152.3593 & 7.6407 & 4.78\\
\hline
\(\omega\)  & \(-0.5\) & \(1\) & \(0.25\) & 256.0000 & 236.4651 & 19.5349 & 7.63\\
            & \(-0.5\) & \(1\) & \(1\)    &  48.0000 &  45.0796 &  2.9204 & 6.08\\
            & \(-0.5\) & \(1\) & \(4\)    &  10.0000 &   9.5206 &  0.4794 & 4.79\\
\hline
\end{tabular}
\end{table}

\section{Conclusion}
\label{sec:conclusion}
For the Gromov--Wasserstein problem, we prove that every optimal coupling is induced by a Borel map under three conditions: (i) the dimension of the source measure is strictly larger than that of the target measure, (ii) the source measure is absolutely continuous, and (iii) both marginals have finite fourth moments. This improves the result on the existence of Monge maps of \citet{dumont2025monge}.

For elliptical marginals satisfying some assumptions, we obtained an explicit optimal value and an affine optimizer in the elliptical coupling class with a fixed common generator. We further proved that this optimizer is globally optimal if and only if the dimensions of two marginal distributions coincide and the ordered dispersion eigenvalues are proportional. Hence, under our elliptical assumptions, strict dimension reduction and absolute continuity of the source measure $\mu$ imply that every globally optimal coupling is induced by a nonlinear Borel map. These results extend the Gaussian-restricted solution of \citet{delon2022gaussian} to elliptical couplings and, in the Gaussian case, disprove their conjecture in general.

We also conducted numerical experiments using neural networks to fit optimal maps from \(\R^2\) to \(\R\) for Gaussian, Student \(t\), and symmetric generalized hyperbolic marginals. For Gaussian marginals with uncorrelated source coordinates, the fitted maps became closer to the optimal affine map as the variance of the first coordinate increased. For all three families of elliptical marginals, the numerical results support our theoretical findings on the relationship between optimality within the class of jointly elliptical couplings and global optimality.

\appendix 

\section{Proofs}\label{sec:proofs}

\subsection{Proofs in Section~\ref{subsec:monge-results}}
\label{subsec:monge-proofs}

For a coupling \(\pi\in\Pi(\mu,\nu)\) with finite second moments, let \((\mathbf{X},\mathbf{Y})\sim\pi\) and define 
\[
M(\pi):=\E_\pi[\mathbf{X}\mathbf{Y}^\top]=\int \x\y^\top\,d\pi(\x,\y).
\]

\begin{lemma}
\label{lem:moment-linearization}
For \(m,n\ge1\), let \(\mu\in\PP_4(\R^m)\) and \(\nu\in\PP_4(\R^n)\) be centered. For every \(\pi\in\Pi(\mu,\nu)\), define $$H(\pi):=\int\norm{\x}^2\norm{\y}^2\,d\pi(\x,\y)
+2\norm{M(\pi)}_F^2.$$ 
Then we have
\begin{equation}
\label{eq:moment-reduction}
\J(\pi)=K_{\mu,\nu}-4H(\pi),
\end{equation}
where the constant \(K_{\mu,\nu}\) depends only on the marginals \(\mu\) and \(\nu\),
\[
\begin{aligned}
K_{\mu,\nu}=\E_{\mu\otimes\mu}\!\left[\norm{\mathbf{X}-\mathbf{X}'}^4\right]+\E_{\nu\otimes\nu}\!\left[\norm{\mathbf{Y}-\mathbf{Y}'}^4\right] -4\E_\mu\!\left[\norm{\mathbf{X}}^2\right]\E_\nu\!\left[\norm{\mathbf{Y}}^2\right].
\end{aligned}
\]
For a fixed matrix \(M\in\R^{m\times n}\), define
\[
L_M(\eta):=\int \bigl(\norm{\x}^2\norm{\y}^2+4\x^\top M\y\bigr)\,d\eta(\x,\y),
\qquad \eta\in\Pi(\mu,\nu).
\]
If \(\pi_0\) minimizes Problem~\eqref{eq:gw} and \(M=M(\pi_0)\), then \(\pi_0\) maximizes \(L_M\) over \(\Pi(\mu,\nu)\). Every maximizer \(\eta\) also minimizes Problem~\eqref{eq:gw} and satisfies \(M(\eta)=M(\pi_0)\).
\end{lemma}

\begin{proof}[Proof of Lemma~\ref{lem:moment-linearization}]

Let \((\mathbf{X},\mathbf{Y})\) and \((\mathbf{X}',\mathbf{Y}')\) be independent with law \(\pi\). In this proof, write \(q(\pi):=\E_{\pi}[\norm{\mathbf{X}}^2\norm{\mathbf{Y}}^2]=\int\norm{\x}^2\norm{\y}^2\,d\pi(\x,\y)\). It holds that 
\begin{align}
\E\bigl[\norm{\mathbf{X}-\mathbf{X}'}^2\norm{\mathbf{Y}-\mathbf{Y}'}^2\bigr]
&=\E\Bigl[\bigl(\norm{\mathbf{X}}^2+\norm{\mathbf{X}'}^2-2\mathbf{X}^\top \mathbf{X}'\bigr)\bigl(\norm{\mathbf{Y}}^2+\norm{\mathbf{Y}'}^2-2\mathbf{Y}^\top \mathbf{Y}'\bigr)\Bigr] \notag\\
&=2\E\bigl[\norm{\mathbf{X}}^2\norm{\mathbf{Y}}^2\bigr]+2\E\norm{\mathbf{X}}^2\E\norm{\mathbf{Y}}^2 \notag \\
&\quad -4\E\bigl[\norm{\mathbf{X}}^2\mathbf{Y}\bigr]^\top\E[\mathbf{Y}]-4\E\bigl[\norm{\mathbf{Y}}^2\mathbf{X}\bigr]^\top\E[\mathbf{X}] +4\sum_{i=1}^m\sum_{j=1}^n\E[X_iY_j]\E[X'_iY'_j] \notag\\
&=2q(\pi)+2\E\norm{\mathbf{X}}^2\E\norm{\mathbf{Y}}^2+4\sum_{i=1}^m\sum_{j=1}^n\bigl(\E[X_iY_j]\bigr)^2 \notag\\
&=2q(\pi)+2\E\norm{\mathbf{X}}^2\E\norm{\mathbf{Y}}^2+4\norm{M(\pi)}_F^2.
\label{eq:mixed-expansion}
\end{align}
Using Equation~\eqref{eq:mixed-expansion}, we obtain that
\begin{align*}
\J(\pi)
&=\E_{\pi\otimes\pi}\!\left[
\bigl(\norm{\mathbf{X}-\mathbf{X}'}^2-\norm{\mathbf{Y}-\mathbf{Y}'}^2\bigr)^2\right]\\
&=\E_{\mu\otimes\mu}\!\left[\norm{\mathbf{X}-\mathbf{X}'}^4\right]
+\E_{\nu\otimes\nu}\!\left[\norm{\mathbf{Y}-\mathbf{Y}'}^4\right]-2\E_{\pi\otimes\pi}\!\left[\norm{\mathbf{X}-\mathbf{X}'}^2\norm{\mathbf{Y}-\mathbf{Y}'}^2\right]\\
&=\E_{\mu\otimes\mu}\!\left[\norm{\mathbf{X}-\mathbf{X}'}^4\right]
+\E_{\nu\otimes\nu}\!\left[\norm{\mathbf{Y}-\mathbf{Y}'}^4\right]-2\Bigl(2q(\pi)+2\E_\mu[\norm{\mathbf{X}}^2]\E_\nu[\norm{\mathbf{Y}}^2]
+4\norm{M(\pi)}_F^2\Bigr)\\
&=K_{\mu,\nu}-4H(\pi).
\end{align*}
This proves Equation~\eqref{eq:moment-reduction}.

Fix \(\pi_0,\eta\in\Pi(\mu,\nu)\) and set $M=M(\pi_0), \Delta M=M(\eta)-M(\pi_0).$ We have
\begin{align*}
L_M(\eta)
&=q(\eta)+4\int \x^\top M\y\,d\eta(\x,\y)\\
&=q(\eta)+4\sum_{i=1}^m\sum_{j=1}^n M_{ij}\int x_i y_j\,d\eta(\x,\y)\\
&=q(\eta)+4\tr\bigl(M^\top (M+\Delta M)\bigr).
\end{align*}
Therefore, 
\begin{equation}
\label{eq:linearized-difference}
L_M(\eta)-L_M(\pi_0)
=q(\eta)-q(\pi_0)+4\tr\bigl(M^\top\Delta M\bigr).
\end{equation}
Since \(\norm{A}_F^2=\tr(A^\top A)\), it follows that
\begin{align}
\norm{M+\Delta M}_F^2
&=\tr\bigl[(M+\Delta M)^\top(M+\Delta M)\bigr] \notag\\
&=\norm{M}_F^2+\tr\bigl(M^\top\Delta M\bigr)+\tr\bigl(\Delta M^\top M\bigr)+\norm{\Delta M}_F^2 \notag\\
&=\norm{M}_F^2+2\tr\bigl(M^\top\Delta M\bigr)+\norm{\Delta M}_F^2.
\label{eq:frobenius-expansion}
\end{align}
Combining Equations~\eqref{eq:linearized-difference} and~\eqref{eq:frobenius-expansion} with the definition of \(H\), we obtain
\begin{align}
H(\eta)-H(\pi_0)
&=q(\eta)-q(\pi_0)+2\bigl(\norm{M+\Delta M}_F^2-\norm{M}_F^2\bigr) \notag\\
&=q(\eta)-q(\pi_0)+4\tr\bigl(M^\top\Delta M\bigr)+2\norm{\Delta M}_F^2 \notag\\
&=L_M(\eta)-L_M(\pi_0)+2\norm{\Delta M}_F^2.
\label{eq:exact-difference}
\end{align}

Finally, suppose that \(\pi_0\) minimizes Problem~\eqref{eq:gw}. By Equation~\eqref{eq:moment-reduction}, it maximizes \(H\). Hence Equation~\eqref{eq:exact-difference} yields
\begin{equation}
\label{eq:linearized-optimality}
L_M(\eta)-L_M(\pi_0)
\le -2\norm{\Delta M}_F^2\le0
\end{equation}
for every \(\eta\in\Pi(\mu,\nu)\).
Consequently, \(\pi_0\) maximizes \(L_M\). If \(L_M(\eta)=L_M(\pi_0)\), the above inequality implies \(\Delta M=0\). Substituting into Equation~\eqref{eq:exact-difference} gives $M(\eta)=M$ and $H(\eta)=H(\pi_0)$.
Thus by Equation~\eqref{eq:moment-reduction}, every maximizer of \(L_M\) minimizes Problem~\eqref{eq:gw}.
\end{proof}

\begin{proposition}
\label{prop:conditional-rigidity}
For \(m,n\ge1\), let \(\mu\in\PP_4(\R^m)\) and \(\nu\in\PP_4(\R^n)\) be centered. Let \(\pi_*\) minimize Problem~\eqref{eq:gw}, and set \(M=M(\pi_*)\) and \(s_M(\x,\y)=\norm{\x}^2\norm{\y}^2+4\x^\top M\y\). Suppose that Borel maps \(\tau_X:\R^m\to\R^p\), \(\tau_Y:\R^n\to\R^q\), and a Borel function \(\bar s:\R^p\times\R^q\to\R\) satisfy
\begin{equation}
\label{eq:factorization}
s_M(\x,\y)=\bar s(\tau_X(\x),\tau_Y(\y))
\quad\text{for all }(\x,\y).
\end{equation}
Let \((\mathbf{X},\mathbf{Y})\sim\pi_*\), and set $\theta=(\tau_X,\tau_Y)_\#\pi_*.$
Denote the conditional distributions by
\[
\mu_{\mathbf{a}}=\operatorname{Law}\bigl(\mathbf{X}\mid\tau_X(\mathbf{X})=\mathbf{a}\bigr),\qquad
\nu_{\mathbf{b}}=\operatorname{Law}\bigl(\mathbf{Y}\mid\tau_Y(\mathbf{Y})=\mathbf{b}\bigr).
\]
Then $\mu_{\mathbf{a}}$ is a point mass or $\nu_{\mathbf{b}}$ is a point mass for \(\theta\)-almost every \((\mathbf{a},\mathbf{b})\).
\end{proposition}

\begin{proof}[Proof of Proposition~\ref{prop:conditional-rigidity}]
Define 
\[
\eta_0:=\int\mu_{\mathbf{a}}\otimes\nu_{\mathbf{b}}\,\theta(d\mathbf{a},d\mathbf{b}).
\]
The marginals of \(\theta\) are \((\tau_X)_\#\mu\) and \((\tau_Y)_\#\nu\). Thus, for Borel sets \(A\subseteq\R^m\) and \(B\subseteq\R^n\),
\begin{gather*}
\eta_0(A\times\R^n)=\int\mu_{\mathbf{a}}(A)\,\theta(d\mathbf{a},d\mathbf{b})=\int\mu_{\mathbf{a}}(A)\,((\tau_X)_\#\mu)(d\mathbf{a})=\mu(A),\\
\eta_0(\R^m\times B)=\int\nu_{\mathbf{b}}(B)\,\theta(d\mathbf{a},d\mathbf{b})=\int\nu_{\mathbf{b}}(B)\,((\tau_Y)_\#\nu)(d\mathbf{b})=\nu(B).
\end{gather*}
This shows that \(\eta_0\in\Pi(\mu,\nu)\). The conditional laws also satisfy \((\tau_X)_\#\mu_{\mathbf{a}}=\delta_{\mathbf{a}}\) and \((\tau_Y)_\#\nu_{\mathbf{b}}=\delta_{\mathbf{b}}\) for \(\theta\)-almost every \((\mathbf{a},\mathbf{b})\), so
\begin{align*}
(\tau_X,\tau_Y)_\#\eta_0
=\int \bigl((\tau_X)_\#\mu_{\mathbf{a}}\bigr)\otimes\bigl((\tau_Y)_\#\nu_{\mathbf{b}}\bigr)\,\theta(d\mathbf{a},d\mathbf{b})=\int \delta_{(\mathbf{a},\mathbf{b})}\,\theta(d\mathbf{a},d\mathbf{b})=\theta.
\end{align*}
By Equation~\eqref{eq:factorization}, it holds that
\[
L_M(\eta_0)=\int s_M(\x,\y)\,d\eta_0(\x,\y)=\int_{\R^p\times\R^q}\bar s(\mathbf{a},\mathbf{b})\,\theta(d\mathbf{a},d\mathbf{b})=\int s_M(\x,\y)\,d\pi_*(\x,\y)=L_M(\pi_*).
\]
Applying Lemma~\ref{lem:moment-linearization}, we obtain \(M(\eta_0)=M\).

For \(1\le i\le m\), \(1\le j\le n\), define
\[
u_i(\mathbf{a},\x)=\tanh x_i-\int\tanh z_i\,\mu_{\mathbf{a}}(d\mathbf{z}),
\qquad
v_j(\mathbf{b},\y)=\tanh y_j-\int\tanh z_j\,\nu_{\mathbf{b}}(d\mathbf{z}).
\]
By construction, it holds that
\begin{equation}
\label{eq:conditional-mean-zero}
\int u_i(\mathbf{a},\x)\,\mu_{\mathbf{a}}(d\x)=0,
\qquad
\int v_j(\mathbf{b},\y)\,\nu_{\mathbf{b}}(d\y)=0.
\end{equation}
Both functions are bounded by \(2\). For \(0<\varepsilon<1/4\), define
\begin{equation*}
\eta_\varepsilon^{ij}(d\x,d\y)
=\int_{\R^p\times\R^q}w_{\mathbf{a},\mathbf{b}}(\x,\y)\,\mu_{\mathbf{a}}(d\x)\nu_{\mathbf{b}}(d\y)\,\theta(d\mathbf{a},d\mathbf{b}),
\end{equation*}
where $w_{\mathbf{a},\mathbf{b}}(\x,\y)=1+\varepsilon u_i(\mathbf{a},\x)v_j(\mathbf{b},\y) > 0.$ By Equation~\eqref{eq:conditional-mean-zero}, we have
\begin{gather*}
\int w_{\mathbf{a},\mathbf{b}}(\x,\y)\,\nu_{\mathbf{b}}(d\y)
=1+\varepsilon u_i(\mathbf{a},\x)\int v_j(\mathbf{b},\y)\,\nu_{\mathbf{b}}(d\y)=1,\\
\int w_{\mathbf{a},\mathbf{b}}(\x,\y)\,\mu_{\mathbf{a}}(d\x)
=1+\varepsilon v_j(\mathbf{b},\y)\int u_i(\mathbf{a},\x)\,\mu_{\mathbf{a}}(d\x)=1,\\
\iint w_{\mathbf{a},\mathbf{b}}(\x,\y)\,\mu_{\mathbf{a}}(d\x)\nu_{\mathbf{b}}(d\y)=1.
\end{gather*}
For Borel sets \(A\subseteq\R^m\) and \(B\subseteq\R^n\),
\begin{gather*}
\eta_\varepsilon^{ij}(A\times\R^n)=\int_{\R^p\times\R^q}\mu_{\mathbf{a}}(A)\,\theta(d\mathbf{a},d\mathbf{b})=\int_{\R^p}\mu_{\mathbf{a}}(A)\,((\tau_X)_\#\mu)(d\mathbf{a})=\mu(A),\\
\eta_\varepsilon^{ij}(\R^m\times B)=\int_{\R^p\times\R^q}\nu_{\mathbf{b}}(B)\,\theta(d\mathbf{a},d\mathbf{b})=\int_{\R^q}\nu_{\mathbf{b}}(B)\,((\tau_Y)_\#\nu)(d\mathbf{b})=\nu(B).
\end{gather*}
Hence, the marginal distributions of $\eta_\varepsilon^{ij}$ are $\mu$ and $\nu$, respectively.
For every bounded Borel function \(h:\R^p\times\R^q\to\R\), it holds that
\begin{align*}
\int h(\tau_X(\x),\tau_Y(\y))\,d\eta_\varepsilon^{ij}(\x,\y)
&=\int_{\R^p\times\R^q}\left[\iint h(\tau_X(\x),\tau_Y(\y))\,w_{\mathbf{a},\mathbf{b}}(\x,\y)\,\mu_{\mathbf{a}}(d\x)\nu_{\mathbf{b}}(d\y)\right]\theta(d\mathbf{a},d\mathbf{b})\\
&=\int_{\R^p\times\R^q}h(\mathbf{a},\mathbf{b})\left[\iint w_{\mathbf{a},\mathbf{b}}(\x,\y)\,\mu_{\mathbf{a}}(d\x)\nu_{\mathbf{b}}(d\y)\right]\theta(d\mathbf{a},d\mathbf{b})\\
&=\int_{\R^p\times\R^q}h(\mathbf{a},\mathbf{b})\,\theta(d\mathbf{a},d\mathbf{b}).
\end{align*}
Therefore, we have $(\tau_X,\tau_Y)_\#\eta_\varepsilon^{ij}=\theta.$ By Equation~\eqref{eq:factorization}, it also holds
\begin{align*}
L_M(\eta_\varepsilon^{ij})
=\int s_M(\x,\y)\,d\eta_\varepsilon^{ij}(\x,\y)=\int_{\R^p\times\R^q}\bar s(\mathbf{a},\mathbf{b})\,\theta(d\mathbf{a},d\mathbf{b})=L_M(\pi_*).
\end{align*}
According to  Lemma~\ref{lem:moment-linearization},
$M(\eta_\varepsilon^{ij})=M=M(\eta_0)$ follows.

Denote $c_i(\mathbf{a})=\Cov_{\mu_{\mathbf{a}}}(X_i,\tanh X_i), d_j(\mathbf{b})=\Cov_{\nu_{\mathbf{b}}}(Y_j,\tanh Y_j).$ For any integrable real random variable \(Z\) and an independent copy \(Z'\), it holds that
\begin{equation}
\label{eq:positive-covariance}
\Cov(Z,\tanh Z)
=\frac12\E[(Z-Z')(\tanh Z-\tanh Z')]\ge0.
\end{equation}
Equality holds in Equation~\eqref{eq:positive-covariance} if and only if \(Z\) is almost surely constant.

By the definitions of \(u_i,v_j,c_i,d_j\), for \(\theta\)-almost every \((\mathbf{a},\mathbf{b})\),
\[
\int x_i u_i(\mathbf{a},\x)\,\mu_{\mathbf{a}}(d\x)=c_i(\mathbf{a}),\qquad
\int y_j v_j(\mathbf{b},\y)\,\nu_{\mathbf{b}}(d\y)=d_j(\mathbf{b}).
\]
Since $M(\eta_0) = M(\eta_\varepsilon^{ij})$, we obtain
\begin{align}
0&=\int x_i y_j\,d(\eta_\varepsilon^{ij}-\eta_0)(\x,\y) \notag\\
&=\varepsilon\int_{\R^p\times\R^q}\left[\iint x_i y_j u_i(\mathbf{a},\x)v_j(\mathbf{b},\y)\,\mu_{\mathbf{a}}(d\x)\nu_{\mathbf{b}}(d\y)\right]\theta(d\mathbf{a},d\mathbf{b}) \notag\\
&=\varepsilon\int_{\R^p\times\R^q}\left[\int x_i u_i(\mathbf{a},\x)\,\mu_{\mathbf{a}}(d\x)\right]\left[\int y_j v_j(\mathbf{b},\y)\,\nu_{\mathbf{b}}(d\y)\right]\theta(d\mathbf{a},d\mathbf{b}) \notag\\
&=\varepsilon\int_{\R^p\times\R^q}c_i(\mathbf{a})d_j(\mathbf{b})\,\theta(d\mathbf{a},d\mathbf{b}).
\label{eq:covariance-perturbation}
\end{align}
Now let \(c(\mathbf{a})=\sum_i c_i(\mathbf{a})\) and \(d(\mathbf{b})=\sum_j d_j(\mathbf{b})\). Summing Equation~\eqref{eq:covariance-perturbation} over \(i,j\) yields
$\int c(\mathbf{a})d(\mathbf{b})\,d\theta=0$.
By Equation~\eqref{eq:positive-covariance}, for \(\theta\)-almost every \((\mathbf{a},\mathbf{b})\), \(c(\mathbf{a}),d(\mathbf{b})\ge0\), with \(c(\mathbf{a})=0\) exactly when \(\mu_{\mathbf{a}}\) is a point mass and \(d(\mathbf{b})=0\) exactly when \(\nu_{\mathbf{b}}\) is a point mass. Therefore, for \(\theta\)-almost every \((\mathbf{a},\mathbf{b})\),
either $c(\mathbf{a})=0$ or $d(\mathbf{b})=0$ holds.
Thus, either \(\mu_{\mathbf{a}}\) is a point mass or \(\nu_{\mathbf{b}}\) is a point mass for \(\theta\)-almost every \((\mathbf{a},\mathbf{b})\).
\end{proof}


\begin{proof}[Proof of Theorem~\ref{thm:monge}]
For every coupling $\pi$, we have
\[
0\le\J(\pi)\le
32\left(\int\norm{\x}^4\,d\mu+\int\norm{\y}^4\,d\nu\right)<\infty.
\]
Since the integrand in Problem~\eqref{eq:gw} is continuous and nonnegative, the existence of a minimizer follows from Proposition~2 of \citet{wang2025quadratic}.

Without loss of generality, assume that $\mu$ and $\nu$ have mean zero and fix an arbitrary minimizer \(\pi_*\). Let \(M=M(\pi_*)\), set \(r=\rank M\le n\), and take a compact singular value decomposition
\[
M=UDV^\top,\qquad U^\top U=V^\top V=I_r,\qquad
D=\diag(\sigma_1,\ldots,\sigma_r),\quad \sigma_i>0.
\]
Here the matrices \(U\) and \(V\) have sizes \(m\times r\) and \(n\times r\), respectively. Define
$\tau_X(\x)=(2DU^\top\x,\norm{\x}^2)$ and 
$\tau_Y(\y)=(2V^\top\y,\norm{\y}^2)$.
Both features take values in \(\R^{r+1}\). Using \(s_M\) defined in Proposition~\ref{prop:conditional-rigidity}, we have
\begin{equation}
\label{eq:feature-inner-product}
\tau_X(\x)\cdot \tau_Y(\y)=s_M(\x,\y).
\end{equation}
When \(r=0\), the first coordinate blocks are absent. For \(r>0\),
\[
\norm{\tau_X(\x)}^2\le4\norm{D}_{\mathrm{op}}^2\norm{\x}^2+\norm{\x}^4,
\qquad
\norm{\tau_Y(\y)}^2\le4\norm{\y}^2+\norm{\y}^4.
\]
Hence the feature marginals \(\alpha=(\tau_X)_\#\mu,\beta=(\tau_Y)_\#\nu\) have finite second moments.

We split the remaining proof into four parts.

(a) We first show that \(\alpha\) is absolutely continuous with respect to \(\Leb^{r+1}\). 

Choose \(\mathbf{e}\in\R^m\) and \(Q\in\R^{m\times(m-r-1)}\) so that \([U,\mathbf{e},Q]\) is orthogonal. Define the map $\Phi:\R^m\longrightarrow\R^m$ by
$\Phi(\x):=(\tau_X(\x),Q^\top\x)$.
Let \((\mathbf{X},\mathbf{Y})\sim\pi_*\). Since \([U,\mathbf{e},Q]\) is orthogonal, every \(\x\in\R^m\) has a unique representation
\[
\x=U\mathbf{z}+\mathbf{e}t+Q\mathbf{c},\qquad
\mathbf{z}\in\R^r,\quad t\in\R,\quad \mathbf{c}\in\R^{m-r-1},
\]
and we can get 
\[
\Phi(\x)=\bigl(2D\mathbf{z},\norm{\mathbf{z}}^2+t^2+\norm{\mathbf{c}}^2,\mathbf{c}\bigr).
\]

Let \(H_+=\{\x:\mathbf{e}^\top\x>0\}\) and \(H_-=\{\x:\mathbf{e}^\top\x<0\}\), and let \(\mu_+\) and \(\mu_-\) be the restrictions of \(\mu\) to \(H_+\) and \(H_-\), respectively. Since \(\mu\ll\Leb^m\), the set \(\{\x:\mathbf{e}^\top\x=0\}\) has \(\mu\)-measure zero and hence \(\mu=\mu_++\mu_-\).

For \((\mathbf{u},v,\mathbf{w})=\Phi(\x)\), the coordinates \(\mathbf{z},t,\mathbf{c}\) in the decomposition \(\x=U\mathbf{z}+\mathbf{e}t+Q\mathbf{c}\) are given by
\[
\mathbf{z}=(2D)^{-1}\mathbf{u},\qquad \mathbf{c}=\mathbf{w},\qquad
t=
\begin{cases}
\sqrt{v-\norm{\mathbf{z}}^2-\norm{\mathbf{w}}^2}, & \x\in H_+,\\[2pt]
-\sqrt{v-\norm{\mathbf{z}}^2-\norm{\mathbf{w}}^2}, & \x\in H_-,
\end{cases}
\]
which implies that $\Phi$ is an one-to-one map on $H^+$ and on $H^-$. Since \(\mu_+,\mu_-\ll\Leb^m\), change of variables on \(H_+\) and \(H_-\) gives \(\Phi_\#\mu_+\ll\Leb^m\) and \(\Phi_\#\mu_-\ll\Leb^m\). Then it follows that
\[
\Phi_\#\mu=\Phi_\#\mu_++\Phi_\#\mu_-\ll\Leb^m.
\]
Since \(\alpha=(\tau_X)_\#\mu\) is the marginal of \(\Phi_\#\mu\) on the first \(r+1\) coordinates, we have \(\alpha\ll\Leb^{r+1}\).

(b) We show that the conditional distributions \(\mu_{\mathbf{a}}(d\x)=\mu(\mathrm{d}\x\mid \tau_X(\x)=\mathbf{a})\) are atomless for \(\alpha\)-almost every \(\mathbf{a}\) when \(m-r\ge2\).

Since \(\Phi(\mathbf{X})=(\tau_X(\mathbf{X}),Q^\top\mathbf{X})\) has a joint density, the conditional law \((Q^\top)_\#\mu_{\mathbf{a}}\) of \(Q^\top \mathbf{X}\) given \(\{\tau_X(\mathbf{X})=\mathbf{a}\}\) has a density for \(\alpha\)-almost every \(\mathbf{a}\). If \(m-r\ge2\), this law is atomless because \(m-r-1\ge1\). For each such \(\mathbf{a}\) and every \(\x\in\R^m\),
\[
\mu_{\mathbf{a}}(\{\x\})\le ((Q^\top)_\#\mu_{\mathbf{a}})(\{Q^\top\x\})=0.
\]
Thus \(\mu_{\mathbf{a}}\) is atomless for \(\alpha\)-almost every \(\mathbf{a}\) whenever \(m-r\ge2\).

(c) We show that \(\tau_Y(\mathbf{Y})\) is determined by \(\tau_X(\mathbf{X})\) under \(\pi_*\).

For any \(\zeta\in\Pi(\alpha,\beta)\), define
$$
\mathfrak L(\zeta)(d\x,d\y)
=\int\mu_{\mathbf{a}}(d\x)\nu_{\mathbf{b}}(d\y)\,\zeta(d\mathbf{a},d\mathbf{b}).
$$
For Borel sets \(A\subseteq\R^m\) and \(B\subseteq\R^n\), 
\[
\begin{aligned}
\mathfrak L(\zeta)(A\times\R^n)
&=\int \mu_{\mathbf{a}}(A)\,\zeta(d\mathbf{a},d\mathbf{b})
=\int \mu_{\mathbf{a}}(A)\,\alpha(d\mathbf{a})=\mu(A),\\
\mathfrak L(\zeta)(\R^m\times B)
&=\int \nu_{\mathbf{b}}(B)\,\zeta(d\mathbf{a},d\mathbf{b})
=\int \nu_{\mathbf{b}}(B)\,\beta(d\mathbf{b})=\nu(B).
\end{aligned}
\]
Thus \(\mathfrak L(\zeta)\in\Pi(\mu,\nu)\). Moreover, \((\tau_X)_\#\mu_{\mathbf{a}}=\delta_{\mathbf{a}}\) and \((\tau_Y)_\#\nu_{\mathbf{b}}=\delta_{\mathbf{b}}\) for \(\zeta\)-almost every \((\mathbf{a},\mathbf{b})\). Hence,
\[
(\tau_X,\tau_Y)_\#\mathfrak L(\zeta)
=\int \bigl((\tau_X)_\#\mu_{\mathbf{a}}\bigr)\otimes
\bigl((\tau_Y)_\#\nu_{\mathbf{b}}\bigr)\,\zeta(d\mathbf{a},d\mathbf{b})
=\int \delta_{(\mathbf{a},\mathbf{b})}\,\zeta(d\mathbf{a},d\mathbf{b})
=\zeta.
\]

Now let \(\theta_*=(\tau_X,\tau_Y)_\#\pi_*\). By Lemma~\ref{lem:moment-linearization}, \(\pi_*\) maximizes \(L_M\) over \(\Pi(\mu,\nu)\). Consequently, by Equation~\eqref{eq:feature-inner-product}, for every \(\zeta\in\Pi(\alpha,\beta)\),
\[
\int \mathbf{a}\cdot \mathbf{b}\,d\zeta
= \int \tau_X(\x)\cdot\tau_Y(\y)\,d\mathfrak L(\zeta)
 = L_M(\mathfrak L(\zeta))
\le L_M(\pi_*)
 = \int \tau_X(\x)\cdot\tau_Y(\y)\,d\pi_*
 = \int \mathbf{a}\cdot \mathbf{b}\,d\theta_*.
\]
Thus \(\theta_*\) solves the problem
\[
\min_{\zeta\in\Pi(\alpha,\beta)}
\int \norm{\mathbf{a}-\mathbf{b}}^2\,\zeta(d\mathbf{a},d\mathbf{b}).
\]
Since \(\alpha\ll\Leb^{r+1}\), 
we know that $\theta_*=(\Id,S)_\#\alpha$
for some Borel map \(S:\R^{r+1}\to\R^{r+1}\) \citep{brenier1991polar, santambrogio2015optimal}, which implies that
\begin{equation}
\label{eq:feature-determinism}
\tau_Y(\mathbf{Y})=S(\tau_X(\mathbf{X}))\qquad\pi_*\text{-a.s.}
\end{equation}

(d) We recover \(\mathbf{Y}\) from \(\tau_Y(\mathbf{Y})\), distinguishing the cases \(r=n\) and \(r<n\).

If \(r=n\), the matrix \(V\) is square and orthogonal, so \(2V^\top\y\) determines \(\y\). 

If \(r<n\), then $m-r\ge m-n+1\ge2$.
By part (b), \(\mu_{\mathbf{a}}\) is atomless for \(\alpha\)-almost every \(\mathbf{a}\). Proposition~\ref{prop:conditional-rigidity} and Equation~\eqref{eq:feature-inner-product} imply that \(\nu_{\mathbf{b}}\) is a point mass for \(\beta\)-almost every \(\mathbf{b}\).

In both cases, \(\nu_{\mathbf{b}}\) is a point mass for \(\beta\)-almost every \(\mathbf{b}\). Then there exists a Borel map \(R:\R^{r+1}\to\R^n\) such that \(\nu_{\mathbf b}=\delta_{R(\mathbf b)}\) for \(\beta\)-almost every \(\mathbf b\). Hence, $\mathbf Y=R(\tau_Y(\mathbf Y))$ holds $\pi_*$-a.s.
Let \(T=R\circ S\circ\tau_X\). By Equation~\eqref{eq:feature-determinism}, we obtain
\[
\mathbf Y=R(S(\tau_X(\mathbf X)))=T(\mathbf X)
\qquad\pi_*\text{-a.s.}
\]
\end{proof}

\begin{proof}[Proof of Example~\ref{ex:equal-dimension-nonmonge}]
Define a coupling $\widehat{\pi}$ by
\[
\widehat{\pi}(dx,dy)
=\mu(dx)\left[\tfrac12\delta_{g(x)}(dy)+\tfrac12\delta_{-g(x)}(dy)\right].
\]
It follows that \(\widehat{\pi}\in\Pi(\mu,\nu)\).

Define the Borel map \(R:\R\to\R\) by
\[
R(y)=
\begin{cases}
-\sqrt{(y^2+228)/20}, & 17\le y^2\le177,\\[2pt]
\sqrt{y^2-171}, & 1431.25\le y^2\le1503.25,\\[2pt]
0, & \text{otherwise}.
\end{cases}
\]
On \([0,1]\), \(g(x)^2=20(x-4.5)^2-228\), while on \([40,41]\), \(g(x)^2=(x-4.5)^2+171\). Substituting either \(y=g(x)\) or \(y=-g(x)\) can give \(4.5+R(y)=x\). Thus, under \(\widehat{\pi}\), we have \(X=4.5+R(Y)\) almost surely. Since \(Y\sim\nu\), we have
$\widehat{\pi}=(4.5+R,\Id)_\#\nu$.

For any random vector \((X,Y)\) with the joint distribution
$\eta\in\Pi(\mu,\nu)$, the pair \((4.5+R(Y),Y)\) has the distribution \(\widehat{\pi}\).  Since \(R\) is an even function and \(\nu\) is symmetric, \(\E[R(Y)Y]=0\) holds. By the translation invariance of \(\mathcal J\), applying Lemma~\ref{lem:moment-linearization} to \((X-4.5,Y)\) and \((R(Y),Y)\), we obtain
\begin{align*}
\J(\eta)-\J(\widehat{\pi})
&=4\Bigl(\E_\eta[R(Y)^2Y^2]
-\E_\eta[(X-4.5)^2Y^2]\Bigr)
+8\Bigl(
\bigl(\E_\eta[R(Y)Y]\bigr)^2
-\bigl(\E_\eta[(X-4.5)Y]\bigr)^2
\Bigr)\\
&=4\Bigl(
\E_\eta\!\left[(R(Y)^2-(X-4.5)^2)Y^2\right]
-2\bigl(\E_\eta[(X-4.5)Y]\bigr)^2
\Bigr).
\end{align*}

Let \(\psi(t)=\int_0^t h(u)\,du\). For \(s,z\in[-4.5,-3.5]\cup[35.5,36.5]\), we have \(h'(u)(s+z)^2\ge 960\) for almost every \(u\) between \(s^2\) and \(z^2\). Then we have
\begin{align*}
\psi(s^2)-\psi(z^2)-h(z^2)(s^2-z^2)
&=(s^2-z^2)\int_0^1
\bigl[h(z^2+t(s^2-z^2))-h(z^2)\bigr]\,dt\\
&=(s-z)^2\int_0^1\int_0^t
h'\bigl(z^2+v(s^2-z^2)\bigr)(s+z)^2\,dv\,dt\ge480(s-z)^2.
\end{align*}
Since \(X-4.5\) and \(R(Y)\) have the same law under \(\eta\), together with \(Y^2=h(R(Y)^2)\), it follows that
\begin{align*}
\E_\eta\bigl[(R(Y)^2-(X-4.5)^2)Y^2\bigr]&=\E_\eta\Bigl[
\psi((X-4.5)^2)-\psi(R(Y)^2)
-h(R(Y)^2)\bigl((X-4.5)^2-R(Y)^2\bigr)\Bigr]\\
&\ge 480\,\E_\eta[(X-4.5-R(Y))^2].
\end{align*}
By applying \(\E_\eta[R(Y)Y]=0\) and \(\E_\eta[Y^2]=\int g(x)^2\,d\mu(x)<235\), 
\begin{align*}
2\bigl(\E_\eta[(X-4.5)Y]\bigr)^2
&=2\bigl(\E_\eta[(X-4.5-R(Y))Y]\bigr)^2\\
&\le 2\E_\eta[Y^2]\,\E_\eta[(X-4.5-R(Y))^2]\\
&\le 470\,\E_\eta[(X-4.5-R(Y))^2].
\end{align*}
Combining these bounds, we can get
\[
\J(\eta)-\J(\widehat\pi)
\ge 40\,\E_\eta[(X-4.5-R(Y))^2].
\]
So $\eta$ is the solution if and only if $X-4.5-R(Y)=0$ $\eta$-almost surely, which implies that $\eta=\widehat{\pi}$.
\end{proof}

\subsection{Proofs in Section~\ref{subsec:elliptical-results}}
\label{subsec:elliptical-proofs}
\label{subsubsec:elliptical-proof}
\label{subsubsec:global-proof}

\begin{proof}[Proof of Proposition~\ref{prop:elliptical-objective}]
Let \(\mathbf{Z}\sim E_d(\mathbf{0},\Omega,\varphi)\), where \(d\le m+n\) and \(\Omega\succeq0\). For any fixed \(\mathbf{t}\in\R^d\), it holds that
\begin{gather*}
\E e^{iu\mathbf{t}^\top \mathbf{Z}}
=1-\frac{u^2}{2}\E(\mathbf{t}^\top \mathbf{Z})^2
+\frac{u^4}{24}\E(\mathbf{t}^\top \mathbf{Z})^4+o(u^4),\\
\varphi(u^2\mathbf{t}^\top\Omega\mathbf{t})
=1+u^2\varphi'(0)\mathbf{t}^\top\Omega\mathbf{t}
+\frac{u^4}{2}\varphi''(0)(\mathbf{t}^\top\Omega\mathbf{t})^2+o(u^4).
\end{gather*}
Since \(\E e^{iu\mathbf{t}^\top \mathbf{Z}}=\varphi(u^2\mathbf{t}^\top\Omega\mathbf{t})\), comparing the coefficients of \(u^2\) and \(u^4\) yields
\begin{equation}
\label{eq:projection-moments}
\E(\mathbf{t}^\top \mathbf{Z})^2=-2\varphi'(0)\mathbf{t}^\top\Omega\mathbf{t},
\qquad
\E(\mathbf{t}^\top \mathbf{Z})^4=12\varphi''(0)(\mathbf{t}^\top\Omega\mathbf{t})^2.
\end{equation}
Hence we can get 
\begin{equation*}
\E[Z_iZ_j]=-2\varphi'(0)\Omega_{ij}
\quad \text{and}\quad
\E[Z_iZ_jZ_kZ_l]
=4\varphi''(0)
(\Omega_{ij}\Omega_{kl}+\Omega_{ik}\Omega_{jl}+\Omega_{il}\Omega_{jk}).
\end{equation*}
Thus for every symmetric matrix \(Q\), 
\begin{equation}
\label{eq:quadratic-form-moment}
\E[(\mathbf{Z}^\top Q\mathbf{Z})^2]
=4\varphi''(0)
\bigl[(\tr(Q\Omega))^2+2\tr(Q\Omega Q\Omega)\bigr].
\end{equation}

Let \(\mathbf{S}=(S_1,\ldots,S_{m+n})\sim E_{m+n}(\mathbf{0},I_{m+n},\varphi)\). If \(S_1=0\) almost surely, then
$\varphi(u^2)=\E[e^{iuS_1}]=1$
for every $u\in\R$,
contradicting to that $\varphi$ is not a constant. Hence \(\mathbb P(S_1\ne0)>0\). Taking \(\mathbf{t}=\mathbf{e}_1\) in Equation~\eqref{eq:projection-moments} gives
$\varphi''(0)=\E[S_1^4] / 12>0$.
Since \(\varphi(0)=1\), it follows that
\[
(\varphi^2)''(0)=2\varphi''(0)+2\bigl(\varphi'(0)\bigr)^2>0.
\]

For an independent copy \(\mathbf{Z}'\), the characteristic function of \(\mathbf{Z}-\mathbf{Z}'\) is $\varphi(\mathbf{t}^\top\Omega\mathbf{t})^2$. Then replacing \(\mathbf{Z}\) by \(\mathbf{Z}-\mathbf{Z}'\) in Equation~\eqref{eq:quadratic-form-moment} yields
\begin{equation}
\label{eq:difference-moment}
\E[((\mathbf{Z}-\mathbf{Z}')^\top Q(\mathbf{Z}-\mathbf{Z}'))^2]
=4(\varphi^2)''(0)
\bigl[(\tr(Q\Omega))^2+2\tr(Q\Omega Q\Omega)\bigr].
\end{equation}

Without loss of generality, assume that \(\mu\) and \(\nu\) have mean zero. Let \(\mathbf{Z}=(\mathbf{X},\mathbf{Y})\), \(\Omega=\Omega_C\), and \(Q=\diag(I_m,-I_n)\). The quantity inside the square in Problem~\eqref{eq:gw} is \((\mathbf{Z}-\mathbf{Z}')^\top Q(\mathbf{Z}-\mathbf{Z}')\). Note that
$\tr(Q\Omega_C)=\tr\Sigma_0-\tr\Sigma_1$ and $
\tr(Q\Omega_C Q\Omega_C)
=\tr(\Sigma_0^2)+\tr(\Sigma_1^2)-2\norm C_F^2$.
Thus by using Equation~\eqref{eq:difference-moment}, we can get Equation~\eqref{eq:elliptical-value}.
\end{proof}


\begin{lemma}
\label{lem:spectral}
For \(m,n\ge1\), let \(\Sigma_0 \in \mathbb{R}_{m\times m}\) and \(\Sigma_1\in \mathbb{R}_{n\times n}\) be positive definite matrices, with eigenvalues \(\alpha_1\ge\cdots\ge\alpha_m>0\) and \(\beta_1\ge\cdots\ge\beta_n>0\), respectively. A block \(C\) satisfies \(\Omega_C\succeq0\) if and only if
\begin{equation}
\label{eq:contraction}
C=\Sigma_0^{1/2}K\Sigma_1^{1/2}
\text{ for some }K\text{ with }\norm K_{\mathrm{op}}\le1.
\end{equation}
Moreover,
$\max_{\Omega_C\succeq0}\norm C_F^2
=\sum_{i=1}^{\min(m,n)}\alpha_i\beta_i$.
If \(P_0,P_1\) are orthogonal eigenbases, one maximizer is 
\[
C_*=P_0\diag(\sqrt{\alpha_i})J
\diag(\sqrt{\beta_j})P_1^\top,
\]
where the \(m\times n\) matrix \(J\) has entries \(J_{ii}=\varepsilon_i\in\{-1,1\}\) for \(i\le\min(m,n)\), and all other entries zero.
\end{lemma}

\begin{proof}
Define \(K=\Sigma_0^{-1/2}C\Sigma_1^{-1/2}\). Since the marginal matrices are positive definite,
\[
\begin{pmatrix}
\Sigma_0^{-1/2}&0\\
0&\Sigma_1^{-1/2}
\end{pmatrix}
\Omega_C
\begin{pmatrix}
\Sigma_0^{-1/2}&0\\
0&\Sigma_1^{-1/2}
\end{pmatrix}
=
\begin{pmatrix}
I_m&K\\
K^\top&I_n
\end{pmatrix}.
\]
The condition $\Omega_C\succeq0$ is equivalent to
$I_n-K^\top K\succeq0$, 
which is equivalent to $\norm K_{\mathrm{op}}\le1.$ Together with \(C=\Sigma_0^{1/2}K\Sigma_1^{1/2}\), this proves Equation~\eqref{eq:contraction}.

Let \(R=P_0^\top KP_1\). Every row and column of \(R\) has squared Euclidean norm at most one, so
\[
\sum_{i=1}^p\sum_{j=1}^q|R_{ij}|^2\le\min(p,q).
\]
Set \(\alpha_{m+1}=\beta_{n+1}=0\), we can get 
\begin{align*}
\norm C_F^2
&=\sum_{i=1}^m\sum_{j=1}^n\alpha_i\beta_j|R_{ij}|^2
\\
&=\sum_{p=1}^m\sum_{q=1}^n
(\alpha_p-\alpha_{p+1})(\beta_q-\beta_{q+1})
\sum_{i=1}^p\sum_{j=1}^q|R_{ij}|^2\\
&\le\sum_{p=1}^m\sum_{q=1}^n
(\alpha_p-\alpha_{p+1})(\beta_q-\beta_{q+1})\min(p,q)
\\
&=\sum_{p=1}^m\sum_{q=1}^n
(\alpha_p-\alpha_{p+1})(\beta_q-\beta_{q+1})
\sum_{i=1}^{\min(m,n)}\mathds{1}_{\{i\le p\}}\mathds{1}_{\{i\le q\}}
\\
&=\sum_{i=1}^{\min(m,n)}\sum_{p=i}^m\sum_{q=i}^n
(\alpha_p-\alpha_{p+1})(\beta_q-\beta_{q+1})
\\
&=\sum_{i=1}^{\min(m,n)}
\left[\sum_{p=i}^m(\alpha_p-\alpha_{p+1})\right]
\left[\sum_{q=i}^n(\beta_q-\beta_{q+1})\right]
=\sum_{i=1}^{\min(m,n)}\alpha_i\beta_i.
\label{eq:spectral-summation}
\end{align*}
Thus, \(\norm C_F^2\) attains its maximum value of \(\sum_{i=1}^{\min(m,n)}\alpha_i\beta_i\) when \(K=P_0JP_1^\top\).
\end{proof}

\begin{proof}[Proof of Theorem~\ref{thm:elliptical}]
Without loss of generality, assume that \(\mathbf{m}_0=\mathbf{m}_1=\mathbf{0}\).

By Proposition~\ref{prop:elliptical-objective} and Lemma~\ref{lem:spectral}, the minimum in Problem~\eqref{eq:egw} is attained by \(\pi_{C_*}\), where
\[
C_*=P_0
\begin{pmatrix}
\diag(\varepsilon_i\sqrt{\alpha_i\beta_i})_{i=1}^n\\
0_{(m-n)\times n}
\end{pmatrix}P_1^\top,
\qquad \varepsilon_i\in\{-1,1\}.
\]
Since \(\norm{C_*}_F^2=\sum_{i=1}^n\alpha_i\beta_i\), substitution into Equation~\eqref{eq:elliptical-value} yields Equation~\eqref{eq:elliptical-minimum}.

From the definitions in \eqref{eq:elliptical-linear-part} and~\eqref{eq:elliptical-map}, it follows that
$T_{\mathrm{ell}}(\x)=A_{\mathrm{ell}}\x$,
$\Sigma_0 A_{\mathrm{ell}}^\top=C_*$,
and 
$A_{\mathrm{ell}}\Sigma_0 A_{\mathrm{ell}}^\top=\Sigma_1$.
For \(\mathbf{X}\sim\mu\), \(\mathbf{t}\in\R^m\), and \(\mathbf{s}\in\R^n\), it yields that
\begin{align*}
\E\exp\!\left(i\mathbf{t}^\top \mathbf{X}+i\mathbf{s}^\top T_{\mathrm{ell}}(\mathbf{X})\right)
&=\E\exp\!\left(i(\mathbf{t}+A_{\mathrm{ell}}^\top\mathbf{s})^\top \mathbf{X}\right)
=\varphi\!\left((\mathbf{t}+A_{\mathrm{ell}}^\top\mathbf{s})^\top\Sigma_0(\mathbf{t}+A_{\mathrm{ell}}^\top\mathbf{s})\right)\\
&=\varphi\!\left(\mathbf{t}^\top\Sigma_0\mathbf{t}+2\mathbf{t}^\top C_*\mathbf{s}+\mathbf{s}^\top\Sigma_1\mathbf{s}\right)
=\varphi\!\left(
\begin{pmatrix}\mathbf{t}\\\mathbf{s}\end{pmatrix}^{\!\top}
\begin{pmatrix}\Sigma_0&C_*\\C_*^\top&\Sigma_1\end{pmatrix}
\begin{pmatrix}\mathbf{t}\\\mathbf{s}\end{pmatrix}
\right).
\end{align*}
Thus we know
$(\mathbf{X},T_{\mathrm{ell}}(\mathbf{X}))\sim E_{m+n}(\mathbf{0},\Omega_{C_*},\varphi)=\pi_{C_*}$, so \(T_{\mathrm{ell}}\) induces the restricted optimal coupling.
\end{proof}

\begin{proof}[Proof of Theorem~\ref{thm:global}]
Let \(\mathbf Z=(Z_1,\ldots,Z_{m+n})^\top\sim E_{m+n}(\mathbf 0,I_{m+n},\varphi)\). Write \(\mathbf Z=R\mathbf U\), where \(R\geq0\) and \(\mathbf U\) is uniformly distributed on the unit sphere in \(\mathbb R^{m+n}\). Moreover, \(R\) and \(\mathbf U\) are independent.

Define \(\mathbf X=(X_1,\ldots,X_m)^\top\) by
$X_p=\sqrt{\alpha_p}\,Z_p
=\sqrt{\alpha_p}\,R U_p$, $1\le p\le m$.
Then \(\mathbf X\sim\mu\) holds. Let \(\mathbf Y=(Y_1,\ldots,Y_n)^\top=T_{\mathrm{ell}}(\mathbf X)\). According to the definition of \(T_{\mathrm{ell}}\), we have
\[
Y_p=\sqrt{\frac{\beta_p}{\alpha_p}}X_p
=\sqrt{\beta_p}\,R U_p,\qquad 1\le p\le n.
\]
Hence \((\mathbf X,\mathbf Y)\) has distribution \((\Id,T_{\mathrm{ell}})_\#\mu\).
Suppose that this coupling is globally optimal, we prove that $m=n$ and the eigenvalues are proportional in this case.

If $m > n$, let \(\beta_p=0\) for \(n<p\le m\). For any \(1\le i<j\le m\), let \(\ell=m+1\) and \(S=U_i+U_j+U_\ell\). Let \(K\in\R^{(m+n)\times(m+n)}\) be a matrix with \(K_{ij}=K_{j\ell}=K_{\ell i}=1\), \(K_{ji}=K_{\ell j}=K_{i\ell}=-1\), and all other entries equal to zero. Define
\[
\mathbf U(t)=\exp\!\left(\frac{tS^2}{2}K\right)\mathbf U,
\qquad
Y_p(t)=\sqrt{\beta_p}\,R U_p(t),\quad 1\le p\le n.
\]
Conditional on \(S=s\), \(\mathbf U\) is uniformly distributed on
\[
\mathcal S_s=\left\{\mathbf u\in\R^{m+n}:
\norm{\mathbf u}=1,\ u_i+u_j+u_\ell=s\right\}.
\]
Let \(Q_s=\exp(ts^2K/2)\). By \(K^\top=-K\) and \(K(\mathbf e_i+\mathbf e_j+\mathbf e_\ell)=\mathbf0\), we know that
\[
\norm{Q_s\mathbf u}=\norm{\mathbf u},
\qquad
(Q_s\mathbf u)_i+(Q_s\mathbf u)_j+(Q_s\mathbf u)_\ell
=u_i+u_j+u_\ell
\]
for every \(\mathbf u\in\R^{m+n}\). Thus \(Q_s\mathcal S_s=\mathcal S_s\). Since \(Q_s\) is orthogonal, 
\[
\begin{aligned}
\mathbb P(\mathbf U(t)\in A\mid S=s)=\mathbb P(Q_s\mathbf U\in A\mid S=s)=\mathbb P(\mathbf U\in A\mid S=s)
\end{aligned}
\]
holds for every Borel set \(A\subseteq\R^{m+n}\) and \(\mathbb P_S\)-almost every \(s\), which yields that \(\mathbf U(t)\overset{\mathrm d}=\mathbf U\). Then \(\mathbf Y(t)\overset{\mathrm d}=\mathbf Y\sim\nu\) follows and the joint distribution of \((\mathbf X,\mathbf Y(t))\) belongs to \(\Pi(\mu,\nu)\) for every \(t\in\R\).

Let \(M(t)=\E[\mathbf X\mathbf Y(t)^\top]\). Since \(\mathbf Y(0)=\mathbf Y\) and the coupling induced by \(T_{\mathrm{ell}}\) is assumed to be globally optimal, Lemma~\ref{lem:moment-linearization} implies that
\begin{equation}
\label{eq:spherical-perturbation-objective}
H(t)=\E[\norm{\mathbf X}^2\norm{\mathbf Y(t)}^2]
+2\norm{M(t)}_F^2
\end{equation}
attains its maximum at \(t=0\). Note that differentiating \(\mathbf U(t)\) and using \(S^2\leq3\) and \(\norm{\mathbf U(t)}=1\) gives
\begin{equation}
\label{eq:spherical-rotation-derivative}
\frac{d\mathbf U(t)}{dt}
=\frac{S^2}{2}K\mathbf U(t),
\qquad
\norm{\frac{d\mathbf U(t)}{dt}}
\leq\frac32\norm{K}_{\mathrm{op}}.
\end{equation}

We first compute the derivative of \(\norm{M(t)}_F^2\) at \(t=0\). By the independence of \(R\) and \(\mathbf U\), for \(1\leq p\leq m\) and \(1\leq q\leq n\),
\begin{equation}
\label{eq:spherical-cross-moment-entry}
M_{pq}(t)=\E[X_pY_q(t)]
=\sqrt{\alpha_p\beta_q}\,\E[R^2]\,\E[U_pU_q(t)].
\end{equation}
Since \(|U_p|\leq1\) and \(|U_q(t)|\leq1\), Equation~\eqref{eq:spherical-rotation-derivative} implies
\[
\left|\frac{d}{dt}\bigl(U_pU_q(t)\bigr)\right|
\leq\frac32\norm{K}_{\mathrm{op}},
\qquad
\left|\frac{d}{dt}U_q(t)^2\right|
\leq3\norm{K}_{\mathrm{op}}.
\]
By the dominated convergence theorem,
\begin{gather*}
\left.\frac{dM_{pq}(t)}{dt}\right|_{t=0}
=\sqrt{\alpha_p\beta_q}\,\E[R^2]\,
\left.\frac{d}{dt}\E[U_pU_q(t)]\right|_{t=0}
=\sqrt{\alpha_p\beta_q}\,\E[R^2]\,
\E\left[U_p\left.\frac{dU_q(t)}{dt}\right|_{t=0}\right],\\[4pt]
\left.\frac{d}{dt}\E[U_q(t)^2]\right|_{t=0}
=2\E\left[U_q\left.\frac{dU_q(t)}{dt}\right|_{t=0}\right].
\end{gather*}
Since \(\mathbf U(t)\overset{\mathrm d}=\mathbf U\), the expectation \(\E[U_q(t)^2]\) is constant. For \(p=q\), the above two equations   give \(\left.\frac{dM_{qq}(t)}{dt}\right|_{t=0}=0\). For \(p\neq q\), by \(\E[U_pU_q]=0\) and Equation~\eqref{eq:spherical-cross-moment-entry}, we have \(M_{pq}(0)=0\). Hence
\begin{equation}
\label{eq:spherical-cross-derivative}
\begin{aligned}
\left.\frac{d}{dt}\norm{M(t)}_F^2\right|_{t=0}
&=2\sum_{p=1}^m\sum_{q=1}^n
M_{pq}(0)\left.\frac{dM_{pq}(t)}{dt}\right|_{t=0}=2\sum_{q=1}^n
M_{qq}(0)\left.\frac{dM_{qq}(t)}{dt}\right|_{t=0}=0.
\end{aligned}
\end{equation}

For the first term in Equation~\eqref{eq:spherical-perturbation-objective}, let \(B=\sum_{p=1}^m\alpha_p U_p^2\). Since \(R\) and \(\mathbf U\) are independent, we have
\begin{equation}
\label{eq:spherical-mixed-moment}
\E[\norm{\mathbf X}^2\norm{\mathbf Y(t)}^2]
=\E[R^4]\sum_{p=1}^n\beta_p\E[B U_p(t)^2].
\end{equation}
By \(0\leq B\leq\alpha_1\), Equation~\eqref{eq:spherical-rotation-derivative} implies
\[
\left|\frac{d}{dt}\bigl(BU_p(t)^2\bigr)\right|
=\left|2BU_p(t)\frac{dU_p(t)}{dt}\right|
\leq3\alpha_1\norm{K}_{\mathrm{op}}.
\]
Applying the dominated convergence theorem and using Equation~\eqref{eq:spherical-rotation-derivative}, 
\begin{equation}
\label{eq:spherical-component-derivative}
\begin{aligned}
\left.\frac{d}{dt}\E[BU_p(t)^2]\right|_{t=0}=2\E\left[
BU_p\left.\frac{dU_p(t)}{dt}\right|_{t=0}
\right]=\E[B S^2 U_p(K\mathbf U)_p].
\end{aligned}
\end{equation}

For \(p=i\), from the definition of \(K\) and Equation~\eqref{eq:spherical-component-derivative}, we know that
\[
\begin{aligned}
\left.\frac{d}{dt}\E[BU_i(t)^2]\right|_{t=0}
&=\E[BS^2U_i(K\mathbf U)_i]
=\E[BU_i(U_i+U_j+U_\ell)^2(U_j-U_\ell)]\\
&=\E[BU_i(U_i^2+U_j^2+U_\ell^2+2U_jU_\ell)(U_j-U_\ell)]+2\E[BU_i^2(U_j+U_\ell)(U_j-U_\ell)]\\
&=2\E[BU_i^2(U_j^2-U_\ell^2)]
=2\sum_{r=1}^m\alpha_r
\left(\E[U_r^2U_i^2U_j^2]
-\E[U_r^2U_i^2U_\ell^2]\right)\\
&=2\alpha_j\left(\E[U_i^2U_j^4]
-\E[U_i^2U_j^2U_\ell^2]\right)
=\alpha_j\E[U_i^2(U_j^4+U_\ell^4-2U_j^2U_\ell^2)]\\
&=\alpha_j\E[U_i^2(U_j^2-U_\ell^2)^2].
\end{aligned}
\]
Similarly, we can have 
\[
\left.\frac{d}{dt}\E[BU_j(t)^2]\right|_{t=0}
=-\alpha_i\E[U_i^2(U_j^2-U_\ell^2)^2].
\]
For \(p\notin\{i,j,\ell\}\), the derivative in Equation~\eqref{eq:spherical-component-derivative} vanishes because \((K\mathbf U)_p=0\).

Since \(H(t)\) attains its maximum at \(t=0\), combining Equations~\eqref{eq:spherical-perturbation-objective}, \eqref{eq:spherical-cross-derivative} and~\eqref{eq:spherical-mixed-moment} yields
\[
\begin{aligned}
0=\left.\frac{dH(t)}{dt}\right|_{t=0}
=\E[R^4]\sum_{p=1}^m\beta_p
\left.\frac{d}{dt}\E[BU_p(t)^2]\right|_{t=0}=\E[R^4]\,\E[U_i^2(U_j^2-U_\ell^2)^2]
(\alpha_j\beta_i-\alpha_i\beta_j).
\end{aligned}
\]
Hence $\beta_i / \alpha_i = \beta_j / \alpha_j$ follows for $1\leq i<j\leq m$.
Since \(\beta_1>0\) and \(\beta_p=0\) for \(n<p\leq m\), this implies \(m=n\) and \(\beta_p=c\alpha_p\) with \(c>0\) for every \(1\leq p\leq m\).

Conversely, suppose that \(m=n\) and \(\beta_p=c\alpha_p\) with \(c>0\) for all \(p\). For any \(\pi\in\Pi(\mu,\nu)\), let \((\mathbf X,\mathbf Y)\) and \((\mathbf X',\mathbf Y')\) be independent with law \(\pi\). Note that
\[
\E[\norm{\mathbf X-\mathbf X'}^2\norm{\mathbf Y-\mathbf Y'}^2]
\leq
\sqrt{
\E[\norm{\mathbf X-\mathbf X'}^4]
\E[\norm{\mathbf Y-\mathbf Y'}^4]
}.
\]
The coupling induced by \(T_{\mathrm{ell}}\) attains this bound since \(\norm{\mathbf Y-\mathbf Y'}^2=c\norm{\mathbf X-\mathbf X'}^2\) almost surely. Then the coupling maximizes \(\E[\norm{\mathbf X-\mathbf X'}^2\norm{\mathbf Y-\mathbf Y'}^2]\) over \(\Pi(\mu,\nu)\) and hence minimizes Problem~\eqref{eq:gw}.
\end{proof}

\bibliographystyle{plainnat}
\bibliography{ref}
\end{document}